\documentclass{biometrika}

\makeatletter
\def\arabic#1{\expandafter\@arabic\csname c@#1\endcsname}
\makeatother

\usepackage{amsmath}
\usepackage{newtxtext}
\usepackage[subscriptcorrection]{newtxmath}
\usepackage{mathtools,bm}
\usepackage{booktabs,enumitem,microtype,array,longtable,threeparttable}
\usepackage{graphicx}
\usepackage{algorithm,algpseudocode}
\usepackage[section]{placeins}
\usepackage[hidelinks,hypertexnames=false]{hyperref}
\usepackage{etoolbox}
\makeatletter
\patchcmd{\@printauthors}{\ifnum\@tempcntb=\@ne{\scshape By}\ \fi}{}{}{\PackageWarning{manuscript}{Author prefix unchanged}}
\makeatother
\hypersetup{pdfauthor={Keying Dai, Lianyan Fu, Zihan Zhang}}

\algrenewcommand{\algorithmicrequire}{\textbf{Input.}}
\algrenewcommand{\algorithmicensure}{\textbf{Output.}}
\allowdisplaybreaks
\setlist[enumerate]{leftmargin=*,itemsep=4pt}
\setlist[itemize]{leftmargin=*,itemsep=3pt}

\counterwithin{theorem}{section}
\counterwithin{assumption}{section}
\makeatletter
\@for\@tempa:=lemma,corollary,definition,example,remark\do{%
  \expandafter\let\csname c@\@tempa\endcsname\c@theorem
  \expandafter\def\csname the\@tempa\endcsname{\thetheorem}%
  \expandafter\def\csname theH\@tempa\endcsname{\theHtheorem}%
}
\newcommand{\fs@biometrikaalgorithm}{%
  \fs@ruled
  \def\@fs@capt##1##2{{\centering\normalfont ##1.\ ##2\par}}%
}
\newcounter{subsubsection}[subsection]

\newcommand{\subsubsection}{%
  \@startsection{subsubsection}{3}{\z@}%
    {-8pt plus -2pt minus -2pt}{2pt}{\normalfont\itshape}%
}
\newcommand{\ps@manuscriptfirst}{%
  \ps@plain
  \let\@oddfoot\@empty
  \let\@evenfoot\@empty
}
\makeatother
\floatstyle{biometrikaalgorithm}
\restylefloat{algorithm}

\newcommand{\E}{\mathbb E}
\newcommand{\Prob}{\mathbb P}

\newcommand{\Cov}{\operatorname{Cov}}
\newcommand{\ind}{\mathbf 1}
\newcommand{\op}{o_{\Prob}}
\newcommand{\Op}{O_{\Prob}}

\newcommand{\calG}{\mathcal G}
\newcommand{\calF}{\mathcal F}

\begin{document}

\jname{Biometrika}
\jyear{}
\jvol{}
\jnum{}
\cyear{}
\copyrightinfo{}
\markboth{}{NCT-AIPW}

\title{Network Causal Trees with Augmented Inverse Probability Weighting under Interference across Clusters}
\author{Keying Dai, Lianyan Fu\textsuperscript{*}, Zihan Zhang}
\affil{School of Mathematics and Statistics, Liaoning University%
  \email{\textsuperscript{*}Corresponding author\enspace
    \href{mailto:fulianyan@lnu.edu.cn}{fulianyan@lnu.edu.cn}}}
\makeatletter
\let\paperTitle\@title
\makeatother
\maketitle
\thispagestyle{manuscriptfirst}

\begin{abstract}
This paper develops a network causal tree estimator for observational
networks subject to interference within and across clusters. The estimator uses joint treatment and exposure probabilities for
augmented inverse probability weighting. Coarse exposure contrasts guide how the tree partitions units by pretreatment characteristics, and refined exposures are used to estimate direct effects as well as within- and cross-cluster spillover effects in each leaf. Under cluster-level approximate neighborhood interference, conditional expected absolute errors in local approximations to outcomes and treatment assignments vanish as the neighborhood radius grows. Theoretical analysis establishes the consistency and double robustness of the estimator. For fixed leaf contrasts, the estimator is asymptotically normal, and the resulting confidence intervals account for network dependence. Monte Carlo simulations demonstrate favorable estimation accuracy and confidence interval coverage. An empirical application illustrates the use of the proposed method.
\end{abstract}


\section{Introduction}
\label{sec:intro}

Classical causal inference commonly relies on the stable unit treatment
value assumption (SUTVA). Its requirement of no interference means that
potential outcomes are unaffected by treatment assignments to other
individuals. This requirement can fail in social, organizational or
geographic networks, where treatment may affect connected individuals
through contact, peer interaction or information transmission.
\citet{hudgens2008} formalize direct and indirect effects under partial
interference, which restricts interference to within clusters.
In practice, interference may also occur across clusters. Under network interference, individuals can differ in how they respond both to their own treatment and to treatment received by others. These differences may be associated with individual characteristics, neighborhood composition, and network structure.

Existing approaches to this problem draw on two related streams of
research. The first develops identification and estimation methods under
interference. Propensity scores provide a basis for adjustment by observed
covariates in observational studies \citep{rosenbaum1983}.
\citet{tchetgen2012} develop inverse probability weighting methods for
observational studies with interference.
\citet{forastiere2021} study observational network data and
use generalized propensity scores to adjust for individual and
neighborhood covariates. \citet{qu2024} develop augmented inverse
probability weighting (AIPW) estimators for heterogeneous direct and
spillover effects under partial interference. Their AIPW approach
combines outcome regression with weighting based on joint probabilities
of treatment and exposure.

The second stream uses tree methods to discover treatment effect
heterogeneity. \citet{athey2016} develop recursive partitioning methods
that identify subpopulations with different causal effects.
Related forest methods estimate heterogeneous effects through ensembles
of adaptive partitions \citep{wager2018,athey2019}.
\citet{bargagli2025} extend causal trees to clustered networks through
network causal trees, allowing heterogeneity in both treatment and
spillover effects to be summarized by individual, neighborhood and
network characteristics. Their framework focuses on randomized
experiments with interference confined within clusters.
These lines of research motivate a tree-based method for observational
networks with cross-cluster interference that uses the joint probabilities
of treatment and exposure for adjustment and estimates multiple contrasts
within a common partition.

Extending these tree methods to observational networks with interference
across clusters also requires accounting for network dependence.
Treatment assignments and outcomes may be correlated across neighboring
clusters, and covariates beyond the immediate neighborhood may be
relevant for confounding adjustment. Under random graph models,
\citet{liwager2022} study asymptotic estimation of direct and indirect
effects. \citet{leung2022} develops
approximate neighborhood interference (ANI) as a framework for studying
network influences that diminish with distance.
\citet{leungloupos2025} examine network confounding and local
approximation of outcome and treatment selection mechanisms.
\citet{emmenegger2025} develop AIPW estimation and inference using
machine learning for observational network data.

We develop network causal trees with augmented inverse probability
weighting (NCT-AIPW) for observational networks with interference within
and across clusters. At each own-treatment level, we pool refined
exposure states with the same within-cluster and cross-cluster exposure
indicators. Pooling can improve sample support for splits on
pretreatment characteristics. Within the resulting common partition,
we use the original exposure counts to estimate direct effects and
within-cluster and cross-cluster exposure contrasts. To estimate direct effects,
we compare own treatment states at fixed network exposure. For each
exposure contrast, we compare conditional mean outcomes across levels of
one exposure component while holding own treatment and the other
exposure component fixed. We account for dependence across connected
clusters when estimating uncertainty.

\begin{figure}[!htbp]
	\centering
	\includegraphics[width=\linewidth]{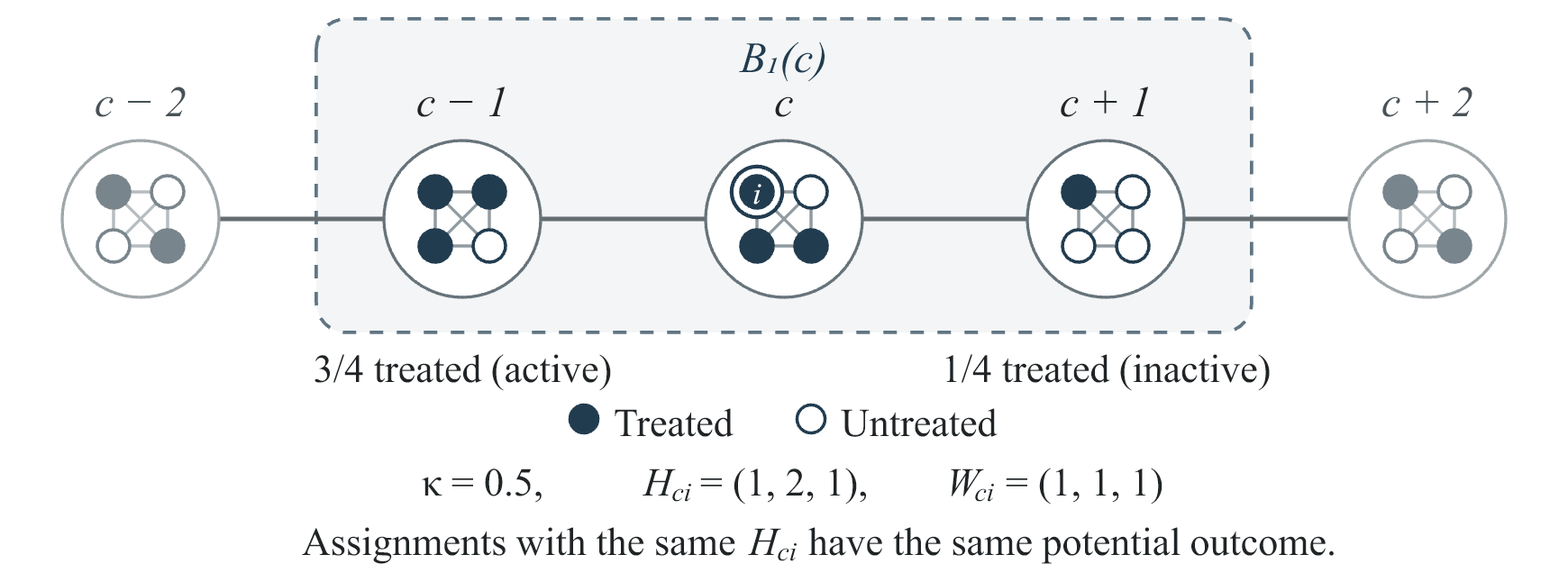}
	\figwidth=\linewidth
	\caption{Refined and coarse exposure mappings in a clustered network.}
	\label{fig:introduction_network}
\end{figure}

This paper makes two main contributions. First, it extends network causal
trees to observational networks with interference within and across clusters.
Coarse exposures guide the construction of a common tree partition, and
refined exposures are used within each leaf to estimate direct effects at
fixed network exposure and contrasts for within- and cross-cluster exposure.
Second, the theory shows that the estimator is doubly robust and uniformly
consistent across a finite set of prespecified leaf effects. The estimator
is asymptotically normal for prespecified leaf effects, and the resulting
confidence intervals account for network dependence.

The remainder of the paper is organized as follows.
Section~\ref{sec:estimation} introduces the network exposure mappings,
the leaf-level estimands, the identification assumptions, and the
NCT-AIPW estimator.
Section~\ref{sec:results} develops the asymptotic theory and feasible
inference. Section~\ref{sec:simulation} presents the simulation design
and results. Section~\ref{sec:application} contains the empirical
application. Section~\ref{sec:discussion} concludes. Proofs of the identification and asymptotic results are provided in
the Supplementary Material.

\section{NCT-AIPW Estimation}
\label{sec:estimation}

This section defines the network exposure mappings and the leaf-level
targets, including direct effects and exposure contrasts. It then
establishes identification of these targets and constructs the NCT-AIPW
estimator. Coarse exposures guide subgroup discovery, while refined
exposures are used for estimation within leaves. 

\subsection{Network structure and exposure mappings}
\label{sec:model}

Let $M$ denote the number of clusters, and let
$\calG_M=(\{1,\ldots,M\},\mathcal A_M)$ be the observed undirected
cluster graph. Cluster $c$ contains $n_c$ individuals, where
$1\leq n_c\leq\bar n<\infty$. Write $B_s(c)=\{c':d_M(c,c')\leq s\}$,
$\mathcal N_c^{\rm ext}=B_1(c)\setminus\{c\}$, where $d_M(c,c')$ is shortest-path cluster distance. Thus
$B_0(c)=\{c\}$, $B_1(c)$ contains $c$ and its adjacent clusters, and
$-B_s(c)$ denotes all clusters outside $B_s(c)$. The vector
$\bm z_{B_s(c)}$ collects every individual treatment in these clusters.
The induced subgraph $\calG_M[B_s(c)]$ retains these vertices and their
edges. Cluster degree is uniformly bounded.

Let $X_M$ collect all observed pretreatment covariates and let
$\calF_M=\sigma(X_M,\calG_M)$ be the complete pretreatment information. Individual $(c,i)$ has binary treatment $Z_{ci}$ and observed outcome $Y_{ci}$. Internal neighbor sets, comparison populations and candidate leaf rules are defined using pretreatment information, with splits based
on individual, neighborhood and network characteristics.

The cluster graph describes connections between clusters, while internal
neighbor sets describe contacts within a cluster. This representation
separates two sources of exposure. Internal exposure records treatment
among contacts of the focal individual in the same cluster. External exposure
records treatment activity in adjacent clusters. These two coordinates
allow subgroup effects to be examined under different combinations of
local treatment intensity and activity in adjacent clusters.
Exposure mappings summarize treatment assignments, while restrictions
on potential outcomes specify how those summaries relate to responses
\citep{aronow2017,savje2024}.
For internal neighbors $\mathcal N_{ci}^{\rm int}$ excluding individual
$i$, define
\[
 G_{ci}^{\rm int}(\bm z)=\sum_{j\in\mathcal N_{ci}^{\rm int}}z_{cj},
 \qquad
 G_c^{\rm ext}(\bm z)=\sum_{c'\in\mathcal N_c^{\rm ext}}
       \ind\{\bar z_{c'}>\kappa\},
\]
where $\bar z_{c'}=n_{c'}^{-1}\sum_{j=1}^{n_{c'}}z_{c'j}$ and
$0\leq\kappa<1$ is prespecified. Set $G_{ci}(\bm z)= \bigl(G_{ci}^{\rm int}(\bm z),G_c^{\rm ext}(\bm z)\bigr)$,
$G_{ci}=G_{ci}(\bm Z)$. The refined and coarse mappings are
\begin{equation*}
\begin{aligned}
 H_{ci}(\bm z)
 &=\bigl(z_{ci},G_{ci}^{\rm int}(\bm z),
                   G_c^{\rm ext}(\bm z)\bigr),
 \qquad H_{ci}=H_{ci}(\bm Z),\\[3pt]
 W_{ci}&=f(H_{ci})
 =\bigl(Z_{ci},\ind\{G_{ci}^{\rm int}>0\},
                   \ind\{G_c^{\rm ext}>0\}\bigr).
\end{aligned}
\end{equation*}
Both mappings use a fixed cluster radius and have finite support under
bounded cluster size and degree. The external count records how many
adjacent clusters have treatment prevalence exceeding $\kappa$.

For example, suppose the focal individual is treated and has two treated
internal neighbors. If the cluster has two adjacent clusters with treatment prevalences $3/4$ and $1/4$, then $\kappa=0.5$ gives
$H_{ci}=(1,2,1)$ and $W_{ci}=(1,1,1)$. The refined state $(1,1,2)$ also
maps to $(1,1,1)$. The coarse representation groups these states by the
presence of internal and external activity, while the refined
representation retains the two counts for leaf effect estimation.

Bold lowercase $\bm z$ denotes a complete treatment vector, ordinary
$z\in\{0,1\}$ denotes own treatment, and
$\boldsymbol g=(g^{\rm int},g^{\rm ext})$ specifies the two exposure
counts. Uppercase $\bm Z$ denotes the actual treatment vector. Initially
write $Y_{ci}(\bm z)$ for the full-assignment potential outcome. The
exposure-sufficiency restriction below permits the shorter notation
$Y_{ci}(z,\boldsymbol g)$.

\begin{assumption}[Consistency and bounded outcomes]
\label{ass:consistency}
Observed outcomes satisfy $Y_{ci}=Y_{ci}(\bm Z)$. With the exposure-indexed
notation justified below, this is $Y_{ci}=Y_{ci}(Z_{ci},G_{ci})$. There is a fixed $B<\infty$ such that all potential outcomes have
absolute value at most $B$, almost surely and uniformly over individuals,
population sizes, and feasible treatment--exposure states.
\end{assumption}

\begin{assumption}[Exact exposure sufficiency]
\label{ass:local_exchangeability}
For every individual and every pair of complete treatment assignments,
\[
 H_{ci}(\bm z)=H_{ci}(\widetilde{\bm z})
 \quad\Longrightarrow\quad
 Y_{ci}(\bm z)=Y_{ci}(\widetilde{\bm z})\quad\text{a.s.}
\]
For each feasible state $(z,\boldsymbol g)$, $Y_{ci}(z,\boldsymbol g)$
denotes this common potential outcome.
\end{assumption}

The assumption permits interference within and across clusters through
the internal and external exposure coordinates. For a fixed own treatment,
assignments with the same exposure counts yield the same potential outcome,
regardless of the identities of treated neighbors or active adjacent
clusters. Since these exposures depend only on treatments in $B_1(c)$,
changes in treatments outside this ball have no effect on the potential
outcome.

\subsection{Effect identification and estimation}
\label{sec:identification}

The two joint states in each comparison share a target population
defined by pretreatment information. For each target individual $(c,i)$ and two supported joint states
$(z,\boldsymbol g)$ and $(z',\boldsymbol g')$, define the individual
contrast by
\[
\begin{aligned}
	\tau_{ci}(z,\boldsymbol g;z',\boldsymbol g')
	&=\E\{Y_{ci}(z,\boldsymbol g)\mid G_{ci}=\boldsymbol g,\calF_M\}\\
	&\quad{}-\E\{Y_{ci}(z',\boldsymbol g')\mid G_{ci}=\boldsymbol g',\calF_M\}.
\end{aligned}
\]

A fixed candidate leaf $\ell$ contains target individuals satisfying its
pretreatment rules. Write $J_{ci\ell}=\ind\{(c,i)\in\ell\}$.
Given $\calF_M$, these indicators and their sum over the common target
population are fixed. For a nonempty leaf, the leaf contrast is the
average of the individual contrasts among its target members,
\begin{equation}
	\tau_\ell(z,\boldsymbol g;z',\boldsymbol g')
	=\frac{\sum_{c=1}^M\sum_{i=1}^{n_c}J_{ci\ell}
		\tau_{ci}(z,\boldsymbol g;z',\boldsymbol g')}
	{\sum_{c=1}^M\sum_{i=1}^{n_c}J_{ci\ell}}.
	\label{eq:target}
\end{equation}
The leaf direct effect at $\boldsymbol g$ is
$\tau_\ell(\boldsymbol g)=\tau_\ell(1,\boldsymbol g;0,\boldsymbol g)$.
Within-cluster and cross-cluster exposure contrasts compare levels of
one exposure component while holding own treatment and the other
exposure component fixed.
For a fixed pair of states, write $\tau_\ell$ for the contrast in
\eqref{eq:target}.

\begin{assumption}[Conditional unconfoundedness]
	\label{ass:unconfoundedness}
	For each target individual, supported $\boldsymbol g$, and $z\in\{0,1\}$,
	\[
	Y_{ci}(z,\boldsymbol g)\perp\!\!\!\perp Z_{ci}
	\mid G_{ci}=\boldsymbol g,\calF_M.
	\]
	Treatment choices may be dependent within and across clusters.
\end{assumption}

The joint probability of own treatment and network exposure is
\begin{equation}
	p_{ci}(z,\boldsymbol g)
	=\Prob(Z_{ci}=z,G_{ci}=\boldsymbol g\mid\calF_M).
	\label{eq:full_information_nuisances}
\end{equation}

\begin{assumption}[Joint-exposure overlap]
	\label{ass:positivity}
	For every displayed state pair, there is a fixed $\eta>0$ such that $p_{ci}(z,\boldsymbol g)\ge\eta$,
	$p_{ci}(z',\boldsymbol g')\ge\eta$ on its common target population, uniformly over the fixed finite leaf
	and comparison family. Tree construction also requires support for the coarse exposure states being compared.
\end{assumption}

For a supported joint state $(z,\boldsymbol g)$, define the observed
outcome regression by
\[
\mu_{ci}(z,\boldsymbol g)
=\E(Y_{ci}\mid Z_{ci}=z,G_{ci}=\boldsymbol g,\calF_M).
\]
Under Assumptions~\ref{ass:consistency}--\ref{ass:positivity}, the
leaf contrast in \eqref{eq:target} is identified by
\[
\tau_\ell(z,\boldsymbol g;z',\boldsymbol g')
=\frac{\sum_{c=1}^M\sum_{i=1}^{n_c}J_{ci\ell}
	\{\mu_{ci}(z,\boldsymbol g)-\mu_{ci}(z',\boldsymbol g')\}}
{\sum_{c=1}^M\sum_{i=1}^{n_c}J_{ci\ell}}.
\]

The coarse exposure mean and probability used for subgroup discovery
are $\mu^{W}_{ci}(w)=\E(Y_{ci}\mid W_{ci}=w,\calF_M)$ and
$p^{W}_{ci}(w)=\Prob(W_{ci}=w\mid\calF_M)$ for supported states $w$.
Since $W=f(H)$, the law of total expectation gives
\begin{equation}
	\mu^{W}_{ci}(w)
	=\sum_{(z,\boldsymbol g):f(z,\boldsymbol g)=w}
	\frac{p_{ci}(z,\boldsymbol g)}
	{p^{W}_{ci}(w)}
	\mu_{ci}(z,\boldsymbol g).
	\label{eq:mixturefull}
\end{equation}
The corresponding probability is
$p^{W}_{ci}(w)=\sum_{f(z,\boldsymbol g)=w}p_{ci}(z,\boldsymbol g)$.
Unsupported refined states have zero weight.

The NCT-AIPW procedure uses all observed clusters for outcome regression,
estimation of the joint probabilities of own treatment and network
exposure, tree construction and leaf effect estimation. A finite family of
candidate leaves is specified before outcomes are used to select
the tree. Conditions for estimation and inference under network
dependence are given in Section~\ref{sec:results}.

Fit the coarse exposure mean and probability on all observed clusters,
denoting their estimates by $\widehat\mu^W_{ci}(w)$ and
$\widehat p^W_{ci}(w)$, respectively. Outcome predictions are bounded,
and estimated probabilities are bounded below by $\varepsilon$, where
$0<\varepsilon<\eta$.
For supported coarse exposure states $w$ and $w'$, define
\[
\widehat\phi^W_{ci}(w)
=\widehat\mu^{W}_{ci}(w)
+\frac{\ind\{W_{ci}=w\}}{\widehat p^{W}_{ci}(w)}
\{Y_{ci}-\widehat\mu^{W}_{ci}(w)\}.
\]
The AIPW score contrast between coarse exposure states $w$ and $w'$ is
$\widehat\Gamma^W_{ci}(w,w')
=\widehat\phi^W_{ci}(w)-\widehat\phi^W_{ci}(w')$.
During tree construction, each candidate split is evaluated by comparing the mean AIPW score contrasts in its two child nodes.

Candidate variables, cutoffs, maximum depth, permitted tree structures
and stopping rules are specified before evaluating split gains. Let $\mathcal C_B$ denote the prespecified set of coarse exposure comparisons, with nonnegative weights $\omega_{w,w'}$ satisfying
$\sum_{(w,w')\in\mathcal C_B}\omega_{w,w'}=1$. These weights are fixed before tree construction.

Consider a split $s$ of parent node $P$ into children $P_L$ and $P_R$.
For each comparison, let $n_P,n_L,n_R$ be the target counts in these
nodes. These counts depend on the state pair, which is left implicit in the notation. Let $\overline\Gamma_t^W(w,w')$ be the mean of
$\widehat\Gamma_{ci}^W(w,w')$ in the parent, left child or right child,
indexed by $t\in\{P,L,R\}$. All counts and means use the common target
population for the comparison. Define the split gain as
\begin{equation}
	\begin{aligned}
		\widehat{\mathrm{Gain}}(s,P)
		=\sum_{(w,w')\in\mathcal C_B}\omega_{w,w'}
		\frac{n_Ln_R}{n_P^2}
		\times
		\{\overline\Gamma_L^W(w,w')-\overline\Gamma_R^W(w,w')\}^2.
	\end{aligned}
	\label{eq:tree}
\end{equation}

The squared difference rewards splits whose children have distinct mean
score contrasts. The factor $n_Ln_R/n_P^2$ accounts for their relative
sizes and favors a more balanced split when the mean difference is held
fixed. The weights determine the contribution of each exposure comparison
to the common partition. Repeated application of this criterion produces
rules that summarize several patterns of response within the same tree.
Admissible children must satisfy the minimum requirements for target
counts, represented clusters and observed support. Select the admissible
split with the largest gain, using a fixed rule to resolve ties.
Stop when no admissible gain exceeds the specified threshold or the
maximum depth is reached.

Once the tree is selected, fit the observed outcome regressions and
the joint probabilities in \eqref{eq:full_information_nuisances} on all
observed clusters. For each supported state $(z,\boldsymbol g)$,
denote the resulting estimates by
$\widehat\mu_{ci}(z,\boldsymbol g)$ and
$\widehat p_{ci}(z,\boldsymbol g)$. Apply the same outcome and probability bounds.
The NCT-AIPW estimator uses the following AIPW score for each joint state
\begin{equation*}
	\begin{aligned}
		\widehat\phi_{ci,M}(z,\boldsymbol g)
		=\widehat\mu_{ci}(z,\boldsymbol g) +
		\frac{\ind\{Z_{ci}=z,G_{ci}=\boldsymbol g\}}
		{\widehat p_{ci}(z,\boldsymbol g)}
		\{Y_{ci}-\widehat\mu_{ci}(z,\boldsymbol g)\}.
	\end{aligned}
\end{equation*}
When the outcome regression and the joint treatment and exposure probabilities take their true values,
$\E\{\phi_{ci,M}(z,\boldsymbol g)\mid\calF_M\}
=\mu_{ci}(z,\boldsymbol g)$.
Write $u=(z,\boldsymbol g)$ and $v=(z',\boldsymbol g')$
for the two refined states in a comparison.

The outcome model predicts the response under the specified joint
state for every target member of the leaf. Observations in that
state also contribute a residual correction weighted by the inverse
joint probability. Averaging the resulting AIPW scores over all
target members gives the leaf mean estimate for that state.
For each selected leaf $\ell$ and supported state
$(z,\boldsymbol g)$, the NCT-AIPW leaf mean estimator is
\[
\widehat\mu_{\ell}(z,\boldsymbol g)
=\frac{\sum_{c=1}^M\sum_{i=1}^{n_c}
	J_{ci\ell}\widehat\phi_{ci,M}(z,\boldsymbol g)}
{\sum_{c=1}^M\sum_{i=1}^{n_c}J_{ci\ell}}.
\]
The corresponding NCT-AIPW leaf effect estimator is
$\widehat\tau_{\ell}(z,\boldsymbol g;z',\boldsymbol g')
=\widehat\mu_{\ell}(z,\boldsymbol g)
-\widehat\mu_{\ell}(z',\boldsymbol g')$.
At a fixed exposure, write
$\widehat\tau_\ell(\boldsymbol g)
=\widehat\tau_\ell(1,\boldsymbol g;0,\boldsymbol g)$
for the estimated direct effect. For a fixed comparison, define the cluster score total as $
\widehat T_{c\ell}
=\sum_{i=1}^{n_c}J_{ci\ell}
\{\widehat\phi_{ci,M}(z,\boldsymbol g)
-\widehat\phi_{ci,M}(z',\boldsymbol g')\}.
$

Algorithm~\ref{alg:nct_aipw} summarizes NCT-AIPW estimation. The recursive
search uses coarse exposure contrasts to select the partition, and
refined AIPW scores provide the effect estimates within its leaves.

\begin{algorithm}[!htbp]
	\caption{NCT-AIPW estimation}
	\label{alg:nct_aipw}
	\small
	\begin{algorithmic}[1]
		\Require Observed outcomes and treatments, pretreatment covariates and
		network, exposure mappings, comparison pairs and their common target
		populations, candidate splitting rules, coarse comparison weights, support
		requirements, outcome bounds, probability floor $\varepsilon$, known
		probabilities when specified, maximum depth $D$, minimum gain $\delta$
		and a fixed rule for ties
		\Ensure Selected tree $\widehat{\mathcal T}$ and NCT-AIPW leaf effect estimates
		\Procedure{NCT-AIPW}{}
		\State Compute $H_{ci}$ and $W_{ci}$ on the complete network
		\State Obtain coarse outcome means and probabilities using all observed clusters
		\State Bound the outcome predictions and floor estimated probabilities at $\varepsilon$
		\State Compute coarse AIPW contrasts $\widehat\Gamma^W_{ci}(w,w')$
		\State Initialize root $P_0$ with all study individuals
		\State $\widehat{\mathcal T}\gets\Call{Grow}{P_0,0}$
		\State Fit refined outcome means and obtain joint probabilities using all observed clusters
		\State Apply the same bounds and compute $\widehat\phi_{ci,M}$ for each supported state
		\For{each terminal leaf $\ell$ of $\widehat{\mathcal T}$}
		\For{each requested supported pair $u=(z,\boldsymbol g)$ and $v=(z',\boldsymbol g')$}
		\State For $a\in\{u,v\}$, set $\widehat\mu_\ell(a)$ to the mean of
		$\widehat\phi_{ci,M}(a)$ over the same target members of $\ell$
		\State $\widehat\tau_\ell(u,v)\gets\widehat\mu_\ell(u)-\widehat\mu_\ell(v)$
		\EndFor
		\EndFor
		\State \Return $\widehat{\mathcal T}$ and the leaf effect estimates
		\EndProcedure
		\Function{Grow}{$P,d$}
		\If{$d\ge D$}
		\State \Return \Call{Leaf}{$P$}
		\EndIf
		\State Let $\mathcal S(P)$ contain candidate splits whose two children satisfy the requirements
		on target counts, represented clusters and observed support
		\If{$\mathcal S(P)=\varnothing$}
		\State \Return \Call{Leaf}{$P$}
		\EndIf
		\State Select $s^\star\in\arg\max_{s\in\mathcal S(P)}
		\widehat{\mathrm{Gain}}(s,P)$ from \eqref{eq:tree} using the fixed rule for ties
		\If{$\widehat{\mathrm{Gain}}(s^\star,P)\le\delta$}
		\State \Return \Call{Leaf}{$P$}
		\EndIf
		\State Split $P$ into $P_L$ and $P_R$ using $s^\star$
		\State $\mathcal T_L\gets\Call{Grow}{P_L,d+1}$
		\State $\mathcal T_R\gets\Call{Grow}{P_R,d+1}$
		\State \Return \Call{Node}{$P,s^\star,\mathcal T_L,\mathcal T_R$}
		\EndFunction
	\end{algorithmic}
\end{algorithm}

\section{Asymptotic Properties}
\label{sec:results}

This section establishes the doubly robust consistency of NCT-AIPW.
It then gives conditions for asymptotic normality and shows how to
construct confidence intervals for prespecified leaf effects under
network dependence.

\subsection{Double robustness and consistency}
\label{sec:network_adjustment}

For radius $s$, construct local outcome and treatment mechanisms on
$\calG_M[B_s(c)]$, retaining the covariates and random factors within
$B_s(c)$. Write their outputs as
$Y_{ci}^{(s)}(\bm z_{B_s(c)})$ and $Z_{ci}^{(s)}$.

\begin{assumption}[ANI for outcomes and treatment choices]
	\label{ass:ani}
	There exist deterministic nonnegative functions $\gamma_M(s)$ and
	$\eta_M(s)$ such that, almost surely,
	\begin{align}
		\max_{c,i}\E\!\left[
		\left|Y_{ci}(Z_{ci},G_{ci})
		-Y_{ci}^{(s)}(\bm Z_{B_s(c)})\right|
		\mathrel{\Big|}\bm Z,\calF_M\right]
		&\leq\gamma_M(s),
		\label{eq:mean_ani}\\
		\max_{c,i}\E\!\left[|Z_{ci}-Z_{ci}^{(s)}|
		\mathrel{\Big|}\calF_M\right]
		&\leq\eta_M(s),
		\label{eq:selection_ani}\\
		\lim_{s\to\infty}\sup_M\max\{\gamma_M(s),\eta_M(s)\}&=0.
		\notag
	\end{align}
	Local outcomes obey the uniform bound in
	Assumption~\ref{ass:consistency}, and local treatment choices are binary.
\end{assumption}

This cluster formulation follows \citet[Assumption~2]{leungloupos2025}.
For $s\geq 1$, the refined state $H_{ci}$ is determined by the network
structure and realized treatment assignments within $B_s(c)$. The approximation error therefore reflects the omission of pretreatment inputs and random factors outside $B_s(c)$. Local pretreatment records contain the covariates and network structure within $B_s(c)$, including observed types and the variables defining comparison populations and candidate leaves. Use $\|d\|_M^2=M^{-1}\sum_{c,i}d_{ci}^2$ on the common target population of each comparison. Define the total prediction errors by
\begin{equation}
	\alpha_M=\max_{\text{comparisons},\,u}\|\widehat p(u)-p(u)\|_M,\qquad
	\beta_M=\max_{\text{comparisons},\,u}\|\widehat\mu(u)-\mu(u)\|_M.
	\label{eq:prediction_errors}
\end{equation}
Here, each comparison is a prespecified contrast between two
joint treatment--exposure states, and $u$ ranges over the two
states in that comparison.

\begin{assumption}[Local approximation for observational adjustment]
	\label{ass:local_approximation}
	There is a deterministic radius sequence $s_M$ such that the joint
	probabilities and outcome means conditional on the corresponding local
	records converge in probability to $p_{ci}(u)$ and $\mu_{ci}(u)$ in $\|\cdot\|_M$,
	uniformly over the required states and comparison populations
	\citep[Section~5]{leungloupos2025}.
\end{assumption}

\begin{assumption}[Leaf size]
	\label{ass:means}
	With probability tending to one, the number of target individuals
	in a candidate leaf divided by the number of clusters $M$ is at
	least a fixed constant $a>0$, uniformly over all candidate leaves
	and prespecified comparisons. The count for each comparison is
	taken over its common target population.
\end{assumption}

Let $\phi^0_{ci,M}(u)$ be the score evaluated at the true functions and
$T^0_{c\ell}=\sum_iJ_{ci\ell}
\{\phi^0_{ci,M}(u)-\phi^0_{ci,M}(v)\}$.
For each leaf, the two linear empirical terms are each summed using the weights $J_{ci\ell}$ and divided by $M$. Let $\mathfrak s_M$ be the largest absolute value of these sums across the two terms, candidate leaves, comparisons, and required states. The consistency result uses the doubly robust principle \citep{bang2005} and controls the product of prediction errors \citep{chernozhukov2018}.

\begin{theorem}[Double robustness and consistency of NCT-AIPW]
	\label{thm:consistency}
	Suppose Assumptions~\ref{ass:consistency}--\ref{ass:positivity}
	and~\ref{ass:means} hold over a fixed finite candidate family.
	Also assume that
	$M^{-1}\sum_c\{T^0_{c\ell}-\E(T^0_{c\ell}\mid\calF_M)\}=\op(1)$
	uniformly over this family. If $\mathfrak s_M=\op(1)$ and either
	$\alpha_M=\op(1)$ with $\beta_M=\Op(1)$, or
	$\beta_M=\op(1)$ with $\alpha_M=\Op(1)$, then
	\[
	\max_{\ell,\,\text{comparisons}}
	|\widehat\tau_\ell-\tau_\ell|=\op(1).
	\]
	The result includes the leaves selected by the tree.
\end{theorem}

\subsection{Asymptotic normality and inference}

For each candidate leaf and comparison, let
$U_{c\ell,M}=\{T^0_{c\ell}-\E(T^0_{c\ell}\mid\calF_M)\}/
\{M^{-1}\sum_{d,j}J_{dj\ell}\}$.
The conditional variance of $M^{-1/2}\sum_c U_{c\ell,M}$ is
$\Omega_{\ell,M}(\calF_M)=M^{-1}\sum_{c,c'}
\Cov(U_{c\ell,M},U_{c'\ell,M}\mid\calF_M)$.
Assume the joint conditional central limit approximation over the fixed
finite family, long run variances uniformly bounded away from zero with
probability tending to one, and the corresponding laws of large numbers
and kernel covariance conditions
\citep{kojevnikov2021}.

\begin{theorem}[Asymptotic normality of NCT-AIPW]
	\label{thm:clt}
	Suppose the conditions of Theorem~\ref{thm:consistency} and the
	network limit conditions above hold. If $\mathfrak s_M=\op(M^{-1/2})$,
	$\alpha_M+\beta_M=\op(1)$,
	$\alpha_M\beta_M=\op(M^{-1/2})$, then, uniformly over the fixed finite candidate family,
	\begin{equation}
		\widehat\tau_{\ell}-\tau_{\ell}
		=\frac1M\sum_{c=1}^MU_{c\ell,M}+\op(M^{-1/2}).
		\label{eq:linear}
	\end{equation}
	For a fixed leaf and contrast, if $\widehat\Omega_{\ell,M}$ is a
	consistent estimate of the positive long run variance,
	then
	\[
	\frac{\sqrt M(\widehat\tau_\ell-\tau_\ell)}
	{\sqrt{\widehat\Omega_{\ell,M}}}
	\xrightarrow{d}N(0,1).
	\]
\end{theorem}

When both auxiliary functions are consistently estimated, form
$\widehat U_{c\ell,M}$ from $U_{c\ell,M}$ by replacing $T^0_{c\ell}$
with $\widehat T_{c\ell}$ and its conditional mean with
$\sum_iJ_{ci\ell}\{\widehat\mu_{ci}(u)-\widehat\mu_{ci}(v)\}$.
For a symmetric network kernel $k_{cc',M}$, the variance estimator is
$\widehat\Omega_{\ell,M}
=\max\{M^{-1}\sum_{c,c'}k_{cc',M}
\widehat U_{c\ell,M}\widehat U_{c'\ell,M},M^{-1}\}$.
The kernel variance estimate based on the true centered scores must
be consistent for $\Omega_{\ell,M}$. Replacing those scores with
their fitted counterparts must change the variance estimate by
$\op(1)$. Both requirements hold uniformly over the candidate family. The 95\% confidence interval for a fixed leaf and contrast is
$\widehat\tau_\ell\pm1.96\sqrt{\widehat\Omega_{\ell,M}/M}$.

For fixed-dimensional working models, let $\widehat\lambda$ solve
$M^{-1}\sum_c\psi_c(\widehat\lambda)=0$. Let $\lambda_M^*$ be the
corresponding working limit, satisfying
$\sum_c\E\{\psi_c(\lambda_M^*)\mid\calF_M\}=0$.
Assume that the conditional Jacobian is uniformly nonsingular, that
the derivatives of the fitting equations and the leaf score satisfy
the relevant laws of large numbers, and that their first-order Taylor
remainders are $\op(M^{-1/2})$.
Assume also that $M^{-1/2}\sum_c\psi_c(\lambda_M^*)=\Op(1)$ and
that the individual score derivatives are uniformly bounded in a
neighborhood of $\lambda_M^*$.
Assume that the combined fitting and evaluation contributions satisfy
the preceding network limit and covariance conditions.
Let $\tau_\ell^*$ be the conditional expectation of the average AIPW
score contrast within leaf $\ell$, evaluated at $\lambda_M^*$.

\begin{theorem}[Joint expansion of NCT-AIPW]
	\label{prop:joint_expansion}
	Under Assumption~\ref{ass:means} and the preceding regularity conditions,
	\begin{equation}
		\widehat\tau_\ell-\tau_\ell^*
		=\frac1M\sum_{c=1}^MW_{c\ell,M}+\op(M^{-1/2}).
		\label{eq:full_joint_expansion}
	\end{equation}
	Each $W_{c\ell,M}$ combines the centered cluster score contribution
	and its parameter fitting contribution.
\end{theorem}

If either model is correct for every required state and target
individual, $\tau_\ell^*=\tau_\ell$. When both are correct, the
parameter fitting contribution vanishes at first order. When the joint
probabilities are known, fitting the outcome regression has no first-order
effect. For inference with fitted models, estimate
the combined contributions and their conditional centers and apply
the same kernel covariance conditions to $W$ in place of $U$.

\section{Simulation}
\label{sec:simulation}

We assess the estimation accuracy and confidence interval coverage of
NCT-AIPW at three network sizes under two error structures. We simulate
500 networks for each size and error structure and evaluate four
combinations of propensity and outcome model specifications on each network.
A separate experiment at $M=2400$ compares tree splitting criteria.

\subsection{Design and estimators}

The network contains $M\in\{600,1200,2400\}$ clusters arranged in a ring.
Each cluster is connected to the preceding and following clusters, with
the last cluster connected to the first. Each cluster contains four
individuals, all connected to one another. We draw $X_{c1}$ and $X_{c2}$
independently from the uniform distribution on $[-1,1]$, with
independent draws across clusters. Given these covariates, individual treatments are
independent Bernoulli variables with probability
$\operatorname{expit}(0.4X_{c1}+0.2X_{c2})$.
Let $B_c=\mathbf1\{X_{c1}>0\}$. The exposure mappings follow
Section~\ref{sec:model}, with $\kappa=0.5$. Internal exposure is the
number of treated individuals among the other three cluster members.
An adjacent cluster is active when at least three of its four members
are treated. External exposure is the number of active clusters among
the two adjacent clusters.
Let $p_c$ denote the treatment probability in cluster $c$.
Conditional on the covariates, the joint state probability factors
into the probabilities of own treatment, internal exposure, and
external exposure. Internal exposure follows $\mathrm{Binomial}(3,p_c)$.
External exposure is the sum of two independent activity indicators
with probabilities $\Pr\{\mathrm{Binomial}(4,p_{c'})\geq 3\}$
for $c'\in\{c-1,c+1\}$. We plug in the fitted treatment
probabilities to estimate the joint state probabilities.

Write $(z,b,e)$ for own treatment and the internal and external counts.
The conditional mean outcome under state $(z,b,e)$ is
\begin{align*}
	F_c(z,b,e)={}&2X_{c1}+1.5X_{c2}+X_{c1}^2
	+(0.8+1.2B_c)z+(0.4+0.4B_c)b\notag\\
	&+(0.6+0.5B_c)e+0.15b^2+0.10e^2+0.25zb+0.20ze.
\end{align*}
The potential outcome under state $(z,b,e)$ is
$Y_{ci}(z,b,e)=F_c(z,b,e)+\xi_c+\varepsilon_{ci}$. For a full assignment
$\mathbf z$,
$Y_{ci}(\mathbf z)=Y_{ci}\bigl(z_{ci},G_{ci}^{\rm int}(\mathbf z),G_c^{\rm ext}(\mathbf z)\bigr)$.
Let $u_c\overset{\mathrm{iid}}\sim\operatorname{Unif}[-0.5,0.5]$ and
$\varepsilon_{ci}\overset{\mathrm{iid}}\sim\operatorname{Unif}[-1,1]$,
independently of the covariates and treatment assignment. The setting
with independent cluster errors uses $\xi_c=u_c$, and the setting
with correlated cluster errors uses $\xi_c=u_c+0.6u_{c-1}+0.6u_{c+1}$,
with indices taken around the ring.
The latter setting introduces shared errors between nearby clusters
and increases the marginal error variance. Errors remain fixed when
treatment assignments change. Their conditional means are zero, so
$\mu_{ci}(z,(b,e))=F_c(z,b,e)$. In this design, outcomes depend on
treatment through $H$, with $\gamma_M(s)=0$ for $s\geq1$ and
$\eta_M(s)=0$ for $s\geq0$. The assignment mechanism also allows the
internal and external contrasts to be interpreted as controlled
spillover effects.

We evaluate three contrasts. Comparing $(1,1,1)$ with $(0,1,1)$ gives
the direct effect $1.25+1.2B_c$. Comparing $(0,2,1)$ with $(0,1,1)$ gives
the internal spillover effect $0.85+0.4B_c$, and comparing $(0,1,1)$
with $(0,1,0)$ gives the external spillover effect $0.70+0.5B_c$.
The true effect in each leaf is the average of the corresponding
individual effects over its target members. The conditional mean function
and treatment assignment mechanism are held fixed across the six settings.

All $M$ clusters and their $4M$ outcomes are used for model fitting,
tree construction and effect estimation. Candidate splits are
$X_{cj}\leq t$, with $j\in\{1,2\}$ and $t\in\{-0.5,0,0.5\}$.
Each child must contain at least 20 clusters. For each of the two coarse
states $(1,1,1)$ and $(0,1,1)$, at least eight clusters in each child
must contain a unit in that state. We select the admissible root split
with the largest gain only if that gain exceeds $0.05$. Otherwise, the root remains
unsplit. Ties are resolved in a fixed order. Tree construction uses
correctly specified models, with $B_c$ included in the outcome model.
Within each replication, the four model specifications use the same
selected partition, so the comparison focuses on leaf-effect estimation.

The correctly specified propensity model includes an intercept,
$X_{c1}$ and $X_{c2}$. The misspecified model includes only an intercept.
The correctly specified outcome model uses
$(1,X_1,X_2,X_1^2,B,z,b,e,b^2,e^2,zB,bB,eB,zb,ze)$.
The misspecified outcome model omits $e^2$, whose coefficient is
$0.10$, leaving 14 terms. Propensity models are fitted by logistic
regression and outcome models by least squares. The four specifications
are $P^+M^+$, $P^+M^-$, $P^-M^+$ and $P^-M^-$. Here $P$ denotes
the propensity model and $M$ the outcome model. The signs $+$ and $-$
indicate correct and misspecified models, respectively. Estimated
probabilities are bounded below by $0.01$, and outcome predictions are
restricted to $[-25,25]$. The derivatives used for variance estimation
account for these bounds. The true probabilities of the reported states
exceed $0.01$.

We compare NCT-AIPW with IPW, normalized IPW and Naive using the same
observations and selected partition. For each state, IPW divides the
sum of weighted outcomes by the total number of target members in the
leaf. Normalized IPW divides this sum by the sum of weights. For the
naive estimator, we compute the unadjusted difference in mean outcomes
between observations in the two joint states within each leaf.
True effects are calculated from the known data-generating process.

For variance estimation, we fit separate models to estimate the
conditional means of the cluster contributions. These centering models
use all 15 outcome terms and the treatment design $(1,X_1,X_2)$.
They are correctly specified in the simulation and shared by all methods
under all four working-model specifications. For each fitted pair of working models,
we use the centering models to estimate each individual's expected contribution.
These expectations are summed over target leaf members to center the
cluster contributions. The conditional means of the fitting scores
are computed by averaging over the 24 refined states under the fitted
assignment distribution used for centering. The variance calculation
combines the centered contributions from effect estimation and model
fitting and accounts for their covariance.

For a fixed candidate leaf and fixed working parameter values, each
cluster contribution depends only on the underlying treatment and error
draws in its cluster and its two neighbors. Conditional on the
pretreatment information, contributions from clusters at graph distance
greater than two therefore have zero covariance. The variance estimator
uses $k_{cc'}=\mathbf1\{d_M(c,c')\leq2\}$.

All three effects are larger when $X_{c1}>0$, so they share the same
true subgroup boundary.

\subsection{Results}
\label{sec:tree_results}\label{sec:simulation_results}

In each replication, we compute squared and absolute errors relative to the
true effect in each leaf and average them across leaves, weighted by leaf size.
Averaging these quantities across replications gives the MSE and MAE.
Monte Carlo standard errors are calculated across independent network
replications, allowing for dependence between leaves from the same
tree. All 500 replications in each network-size and error setting enter
every method comparison.

The pointwise 95\% confidence intervals use the critical value $1.96$.
We weight empirical coverage and mean interval width by the observed
leaf proportions.

At $M=600$, the tree selects the true split $X_{c1}\leq0$ in 494 of
500 replications under each error structure. At $M=1200$ and $M=2400$,
the tree selects the true split in all 500 replications under each
error structure.

\begin{figure}[H]
	\centering
	\includegraphics[width=\linewidth]{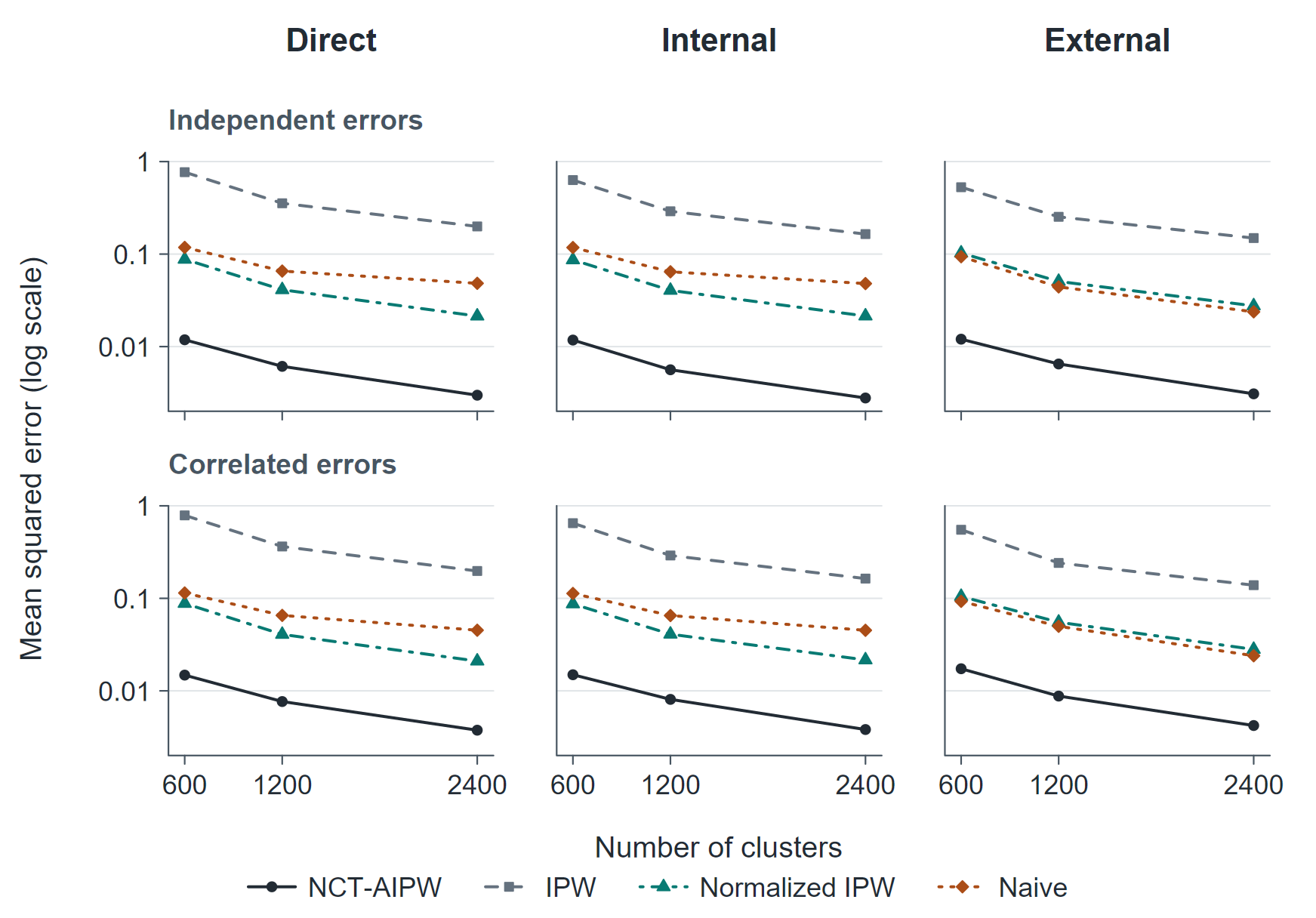}
	\figwidth=\linewidth
	\caption{MSE by network size when both models are correct.}
	\label{fig:simulation_mse}
\end{figure}

Figure~\ref{fig:simulation_mse} compares the MSEs of the four methods
across network sizes when both working models are correctly specified.
Under both error structures, the MSE of NCT-AIPW decreases as $M$
increases for each of the three contrasts. For example, under
correlated errors, the MSE for the direct contrast decreases from
$0.0148$ at $M=600$ to $0.0077$ at $M=1200$ and $0.0038$ at $M=2400$.
NCT-AIPW has the lowest MSE in all the comparisons shown.

\begin{table}[!htbp]
	\newcommand{\msemaecell}[2]{{%
			\renewcommand{\arraystretch}{0.85}%
			\begin{tabular}[t]{@{}r@{}}#1\\#2\end{tabular}}}
	\centering
	\renewcommand{\tablefont}{\normalsize}
	\setlength{\tabcolsep}{4pt}
	\tbl{Monte Carlo simulation results at $M=2400$ under correlated cluster errors.}{%
		\begin{threeparttable}
			\begin{tabular*}{\linewidth}{@{\extracolsep{\fill}}llrrr@{}}
				\toprule
				Models & Method & Direct & Internal & External \\
				\midrule
				$P^+M^+$ & NCT-AIPW & \msemaecell{0.0038 (0.0002)}{0.0492 (0.0012)} & \msemaecell{0.0038 (0.0002)}{0.0493 (0.0012)} & \msemaecell{0.0042 (0.0002)}{0.0520 (0.0013)} \\
				$P^+M^+$ & IPW & \msemaecell{0.1974 (0.0122)}{0.3109 (0.0085)} & \msemaecell{0.1635 (0.0103)}{0.2822 (0.0078)} & \msemaecell{0.1387 (0.0091)}{0.2521 (0.0074)} \\
				$P^+M^+$ & Normalized IPW & \msemaecell{0.0210 (0.0009)}{0.1156 (0.0027)} & \msemaecell{0.0216 (0.0009)}{0.1173 (0.0026)} & \msemaecell{0.0281 (0.0015)}{0.1289 (0.0033)} \\
				$P^+M^+$ & Naive & \msemaecell{0.0452 (0.0017)}{0.1748 (0.0036)} & \msemaecell{0.0451 (0.0017)}{0.1742 (0.0037)} & \msemaecell{0.0239 (0.0012)}{0.1210 (0.0030)} \\
				\addlinespace
				$P^+M^-$ & NCT-AIPW & \msemaecell{0.0038 (0.0002)}{0.0493 (0.0012)} & \msemaecell{0.0038 (0.0002)}{0.0493 (0.0012)} & \msemaecell{0.0042 (0.0002)}{0.0520 (0.0013)} \\
				$P^+M^-$ & IPW & \msemaecell{0.1974 (0.0122)}{0.3109 (0.0085)} & \msemaecell{0.1635 (0.0103)}{0.2822 (0.0078)} & \msemaecell{0.1387 (0.0091)}{0.2521 (0.0074)} \\
				$P^+M^-$ & Normalized IPW & \msemaecell{0.0210 (0.0009)}{0.1156 (0.0027)} & \msemaecell{0.0216 (0.0009)}{0.1173 (0.0026)} & \msemaecell{0.0281 (0.0015)}{0.1289 (0.0033)} \\
				$P^+M^-$ & Naive & \msemaecell{0.0452 (0.0017)}{0.1748 (0.0036)} & \msemaecell{0.0451 (0.0017)}{0.1742 (0.0037)} & \msemaecell{0.0239 (0.0012)}{0.1210 (0.0030)} \\
				\addlinespace
				$P^-M^+$ & NCT-AIPW & \msemaecell{0.0035 (0.0002)}{0.0478 (0.0011)} & \msemaecell{0.0036 (0.0002)}{0.0472 (0.0012)} & \msemaecell{0.0037 (0.0002)}{0.0490 (0.0012)} \\
				$P^-M^+$ & IPW & \msemaecell{0.3408 (0.0165)}{0.4145 (0.0098)} & \msemaecell{0.3296 (0.0148)}{0.4125 (0.0092)} & \msemaecell{0.0925 (0.0051)}{0.2321 (0.0057)} \\
				$P^-M^+$ & Normalized IPW & \msemaecell{0.0452 (0.0017)}{0.1748 (0.0036)} & \msemaecell{0.0451 (0.0017)}{0.1742 (0.0037)} & \msemaecell{0.0239 (0.0012)}{0.1210 (0.0030)} \\
				$P^-M^+$ & Naive & \msemaecell{0.0452 (0.0017)}{0.1748 (0.0036)} & \msemaecell{0.0451 (0.0017)}{0.1742 (0.0037)} & \msemaecell{0.0239 (0.0012)}{0.1210 (0.0030)} \\
				\addlinespace
				$P^-M^-$ & NCT-AIPW & \msemaecell{0.0037 (0.0002)}{0.0485 (0.0012)} & \msemaecell{0.0037 (0.0002)}{0.0479 (0.0012)} & \msemaecell{0.0038 (0.0002)}{0.0500 (0.0012)} \\
				$P^-M^-$ & IPW & \msemaecell{0.3408 (0.0165)}{0.4145 (0.0098)} & \msemaecell{0.3296 (0.0148)}{0.4125 (0.0092)} & \msemaecell{0.0925 (0.0051)}{0.2321 (0.0057)} \\
				$P^-M^-$ & Normalized IPW & \msemaecell{0.0452 (0.0017)}{0.1748 (0.0036)} & \msemaecell{0.0451 (0.0017)}{0.1742 (0.0037)} & \msemaecell{0.0239 (0.0012)}{0.1210 (0.0030)} \\
				$P^-M^-$ & Naive & \msemaecell{0.0452 (0.0017)}{0.1748 (0.0036)} & \msemaecell{0.0451 (0.0017)}{0.1742 (0.0037)} & \msemaecell{0.0239 (0.0012)}{0.1210 (0.0030)} \\
				\bottomrule
			\end{tabular*}
			\begin{tablenotes}[flushleft]
				\small
				\raggedright
				\item[] \emph{Note.} The first line reports MSE and the second MAE.
				Parentheses give the corresponding Monte Carlo standard errors.
			\end{tablenotes}
	\end{threeparttable}}
	\label{tab:sim_extension_errors_main}
\end{table}

Table~\ref{tab:sim_extension_errors_main} reports results at $M=2400$
with correlated errors. When both models are correct, NCT-AIPW has
MSEs of $0.0038,0.0038,0.0042$ and MAEs of $0.0492,0.0493,0.0520$
for the direct, internal and external contrasts, respectively.
NCT-AIPW has the lowest MSE and MAE among the four methods in all
12 combinations of model specification and effect contrast shown in
Table~\ref{tab:sim_extension_errors_main}.

\begin{figure}[!htbp]
	\centering
	\includegraphics[width=\linewidth]{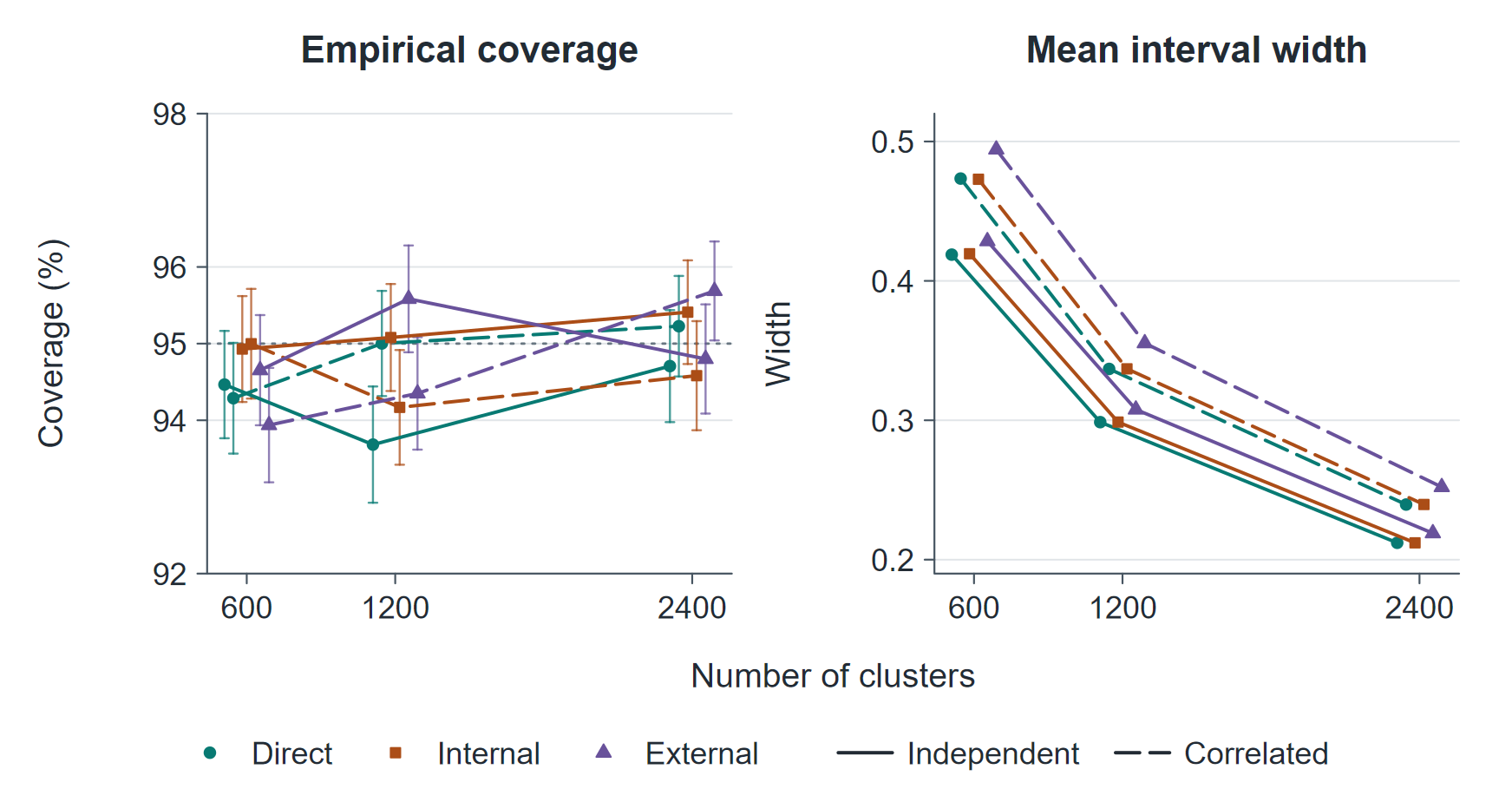}
	\figwidth=\linewidth
	\caption{NCT-AIPW coverage and mean interval width by network size. }
	\label{fig:simulation_intervals}
\end{figure}

Figure~\ref{fig:simulation_intervals} shows empirical coverage and mean
confidence interval width across network sizes when both working models
are correctly specified. Solid and dashed lines denote independent and
correlated cluster errors, respectively. Coverage error bars extend
one Monte Carlo standard error in each direction. Empirical coverage
ranges from 93.68\% to 95.69\%. Mean interval widths decrease as $M$
increases for all three contrasts under both error structures. For the
direct contrast, the mean width decreases from $0.4188$ at $M=600$ to
$0.2121$ at $M=2400$ with independent errors and from $0.4734$ to
$0.2395$ with correlated errors. Intervals are wider under correlated
errors, a setting with both cross-cluster covariance and a larger
marginal variance for the cluster error.

\begin{table}[!htbp]
	\centering
	\renewcommand{\tablefont}{\normalsize}
	\setlength{\tabcolsep}{4pt}
	\tbl{NCT-AIPW interval coverage at $M=2400$.}{%
		\begin{threeparttable}
			\begin{tabular*}{\linewidth}{@{\extracolsep{\fill}}llrrr@{}}
				\toprule
				Errors & Models & Direct & Internal & External \\
				\midrule
				Independent & $P^+M^+$ & 94.71 (0.73) & 95.41 (0.68) & 94.80 (0.71) \\
				Independent & $P^+M^-$ & 95.09 (0.70) & 95.70 (0.64) & 94.41 (0.73) \\
				Independent & $P^-M^+$ & 94.50 (0.71) & 95.62 (0.66) & 95.10 (0.68) \\
				Independent & $P^-M^-$ & 95.20 (0.70) & 94.81 (0.71) & 94.62 (0.71) \\
				Correlated & $P^+M^+$ & 95.23 (0.66) & 94.58 (0.71) & 95.69 (0.65) \\
				Correlated & $P^+M^-$ & 94.92 (0.67) & 94.28 (0.73) & 95.79 (0.64) \\
				Correlated & $P^-M^+$ & 95.12 (0.68) & 94.39 (0.72) & 95.40 (0.65) \\
				Correlated & $P^-M^-$ & 94.53 (0.71) & 93.91 (0.75) & 95.59 (0.65) \\
				\bottomrule
			\end{tabular*}
			\begin{tablenotes}[flushleft]
				\small
				\raggedright
				\item[] \emph{Note.} Coverage (\%). Monte Carlo SEs in parentheses.
			\end{tablenotes}
	\end{threeparttable}}
	\label{tab:sim_extension_main_coverage}
\end{table}

At $M=2400$, empirical coverage ranges from 94.28\% to 95.79\%
across the two error structures and the specifications in which at
least one working model is correctly specified. The intervals underlying
Table~\ref{tab:sim_extension_main_coverage} use the correctly specified
centering models described above, including when both working models
are misspecified.

With correlated errors at $M=2400$ and both working models correctly
specified, mean interval widths for the direct, internal and external
contrasts are $0.2395$, $0.2396$ and $0.2521$ for NCT-AIPW,
compared with $0.5518$, $0.5520$ and $0.6101$ for normalized IPW.

\subsection{Comparison of splitting criteria}
\label{sec:split_comparison}

We use the ring design with $M=2400$ to assess recovery of the true split
$X_{c1}\leq0$. To vary the strength of effect heterogeneity, we multiply
the coefficients of $zB_c$, $bB_c$ and $eB_c$ by $\lambda\in\{1,0.5\}$.
We use the same covariate and treatment draws for both values of
$\lambda$ and both error structures. Each setting has 500 replications,
with all four criteria evaluated on the same data within a replication.

For each exposure mapping, we compare Horvitz--Thompson (HT) and AIPW
scores using the same fitted joint probabilities. The HT score uses
the inverse-probability-weighted outcome for each state. The AIPW score
adds an inverse-probability-weighted residual to the predicted outcome
for that state.
At the root, substituting the HT score contrast into \eqref{eq:tree}
gives the increase in the in-sample objective of
\citet[eq.~(14)]{bargagli2025}, evaluated here with estimated
joint probabilities. Coarse splitting compares treated
and untreated individuals with both exposure indicators equal to one.
Refined splitting compares treated and untreated individuals with both
exposure counts equal to one. AIPW uses the correctly specified
outcome model, including $B_c$ and its interactions. Coarse probabilities
and outcome means are obtained from the fitted refined states by
\eqref{eq:mixturefull}, with the same probability and prediction bounds
as above.

The four criteria consider the same six candidate splits and use a
common support rule. Each child must contain at least 20 clusters.
For each of the two refined states used for splitting, at least eight
clusters in each child must contain a unit in that state.
We select the admissible root split with the largest gain if that gain
is positive. We also examine the $0.05$ threshold used in the preceding
simulation. We use the same refined AIPW scores
for leaf estimation after each tree is selected.

\begin{table}[!htbp]
	\centering
	\renewcommand{\tablefont}{\normalsize}
	\tbl{True split recovery at $M=2400$ with correlated errors.}{%
		\begin{threeparttable}
			\begin{tabular*}{\linewidth}{@{\extracolsep{\fill}}rrrrr@{}}
				\toprule
				& \multicolumn{2}{c}{Coarse}
				& \multicolumn{2}{c}{Refined} \\
				\cmidrule(lr){2-3}\cmidrule(lr){4-5}
				$\lambda$ & HT & AIPW & HT & AIPW \\
				\midrule
				1.0 & 92.0 & 100.0 & 53.6 & 100.0 \\
				0.5 & 65.4 & 99.2 & 27.6 & 99.8 \\
				\bottomrule
			\end{tabular*}
			\begin{tablenotes}[flushleft]
				\small
				\raggedright
				\item[] \emph{Note.} Recovery rates (\%) with a zero stopping threshold.
			\end{tablenotes}
	\end{threeparttable}}
	\label{tab:split_comparison}
\end{table}

Table~\ref{tab:split_comparison} reports results with correlated cluster
errors and a zero stopping threshold. AIPW recovers the true split more
often than HT for both exposure mappings at each value of $\lambda$.
At $\lambda=1$, both AIPW criteria recover the true split in all
replications. At $\lambda=0.5$, the recovery rates are 99.2\% for coarse
AIPW and 99.8\% for refined AIPW. With the $0.05$ stopping threshold,
the corresponding rates are 97.2\% and 95.6\%.
All six candidate cuts pass both the common support check and the check
based on coarse states alone.
A coarse state has at least as much probability mass as any of its
component refined states, so its inverse-probability weight is no larger.

We also benchmark the original HT criteria in a randomized design with
independent four-person clusters and treatment probability $0.5$.
Exposure records whether any other cluster member is treated. Known
joint state probabilities follow from enumerating the 16 possible
assignments within a cluster. We split the clusters equally into
discovery and estimation samples. On the discovery sample, we compare
the in-sample HT criterion and the variance-penalized honest HT criterion
of \citet[eqs.~(14)--(15)]{bargagli2025} with coarse AIPW. All three
criteria target the same direct contrast at fixed exposure, and we use
the same AIPW estimator to evaluate their selected trees on the
estimation sample.
With $M=2400$ and 500 replications, both HT criteria recover the
true split at $\lambda=1$ in 99.6\% of replications, while coarse AIPW
with the correctly specified outcome model recovers it in 100.0\%.
At $\lambda=0.5$, the corresponding rates are 90.0\%, 90.0\% and
100.0\%.

\section{Empirical Application}
\label{emp:study}
\label{sec:application}

We illustrate NCT-AIPW using data from a randomized dyadic experiment
on cooperation with a programmed partner. The main analysis focuses on
participants who were told that their partner was a robot. We first
use a tree to identify subgroups. Within each leaf, we then estimate
the effect of partner cooperation by comparing always-cooperative and
always-defecting partners. The selected tree defines subgroups by age.
A separate joint analysis estimates overall effects using all four
combinations of partner presentation and strategy.

\subsection{Data sources, design, and covariates}

We use Study 2 of \citet{humanbot2025}, conducted in January and
February 2024. The study separately randomized the programmed partner's
presentation (robot or human) and strategy.
The Study 2 data and replication code are available on the Open Science
Framework \citep{humanbotOSF2025}.

The public data contain 2,118 retained participants. The joint
analysis includes the 1,041 participants assigned to an
always-cooperative or always-defecting partner. The main analysis uses
the 545 participants in this sample who were told that their partner
was a robot. Of these, 267 were assigned to an always-cooperative
partner and 278 to an always-defecting partner. The outcome
$Y_i\in[0,1]$ is the proportion of cooperative decisions over the ten
rounds of the first phase. The outcome model includes age and sex. We
replace missing ages with the sample median and include an indicator
for missing age. We use indicator variables for sex categories and a
separate indicator for missing sex.

We represent each dyad as two singleton clusters joined by an edge,
one for the participant and one for the programmed partner. The
network for the main analysis has 1,090 nodes and 545 edges, with one
observed outcome per dyad. Dyads are the independent sampling units.
We omit the cluster index from notation for individual quantities.

Let $b(i)$ be participant $i$'s partner. The indicator $Z_i=1$ denotes
robot presentation, and $Z_i=0$ denotes human presentation.
The partner strategy is $Z_{b(i)}=1$ for cooperation and $Z_{b(i)}=0$
for defection. Within-cluster exposure is zero, and the partner's
strategy determines cross-cluster exposure. The refined and coarse
mappings coincide, with $H_i=(Z_i,0,Z_{b(i)})$ and
$Y_i(\bm z)=Y_i(z_i,0,z_{b(i)})$.

In the retained robot sample, we assume that partner strategy is assigned
independently of the potential outcomes given $\calF_M$, with
$p_i(1,\boldsymbol g)=1/2$ for $\boldsymbol g\in\{(0,0),(0,1)\}$.
For each selected leaf $\ell$, the target effect of partner
cooperation is $\tau_\ell(1,(0,1);1,(0,0))$, as defined in
Section~\ref{sec:identification}.

\subsection{Empirical results}

\subsubsection{Partner cooperation effects by age}

We first fit a fractional logistic outcome model using all 545 dyads.
The model includes exposure indicators and common covariate slopes.
We use a ridge penalty of $0.005$ and leave the overall intercept
unpenalized. For each participant, we compute the AIPW scores for joint states
$(1,(0,1))$ and $(1,(0,0))$ using the fitted outcome model and the
assignment probabilities above. Their difference is the individual
score contrast for partner cooperation.

We use these coarse-exposure score contrasts and the split gain in
\eqref{eq:tree} to select the tree. We consider splits on age and sex.
The maximum tree depth is three.
Each child must contain at least 40 participants, including at least
20 assigned to each strategy. Candidate age cutoffs are the midpoints
between successive distinct observed ages. At each split, participants
with a missing value for the splitting variable follow the right
branch. The selected tree splits only on age and has five leaves.

\begin{figure}[H]
	\centering
	\includegraphics[width=.90\linewidth]{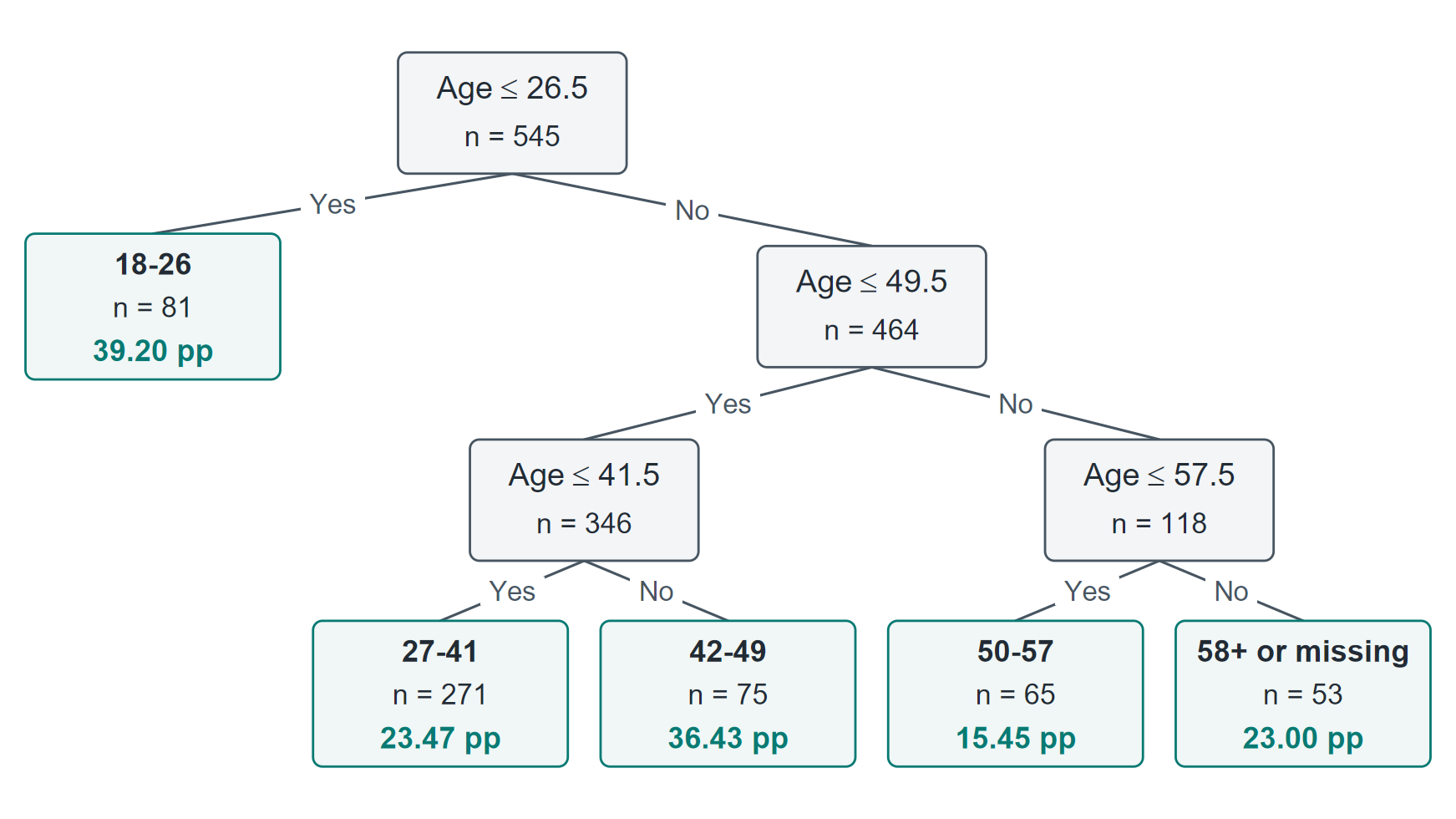}
	\figwidth=\linewidth
	\caption{Selected tree for partner cooperation.}
	\label{fig:empirical_tree}
\end{figure}

After selecting the tree, we estimate the effect within each leaf by
averaging the AIPW score contrasts of participants in that leaf.
Because the coarse and refined exposure mappings coincide, we use
the same score contrasts for tree selection and leaf estimation.
Figure~\ref{fig:empirical_tree}
shows the selected tree, node sizes $n$ and leaf effect estimates in
percentage points (pp).

We use a dyad-level CR1 sandwich estimator for the covariance matrix of
the leaf effect estimates. It combines centered AIPW scores with
contributions from fitting the outcome model.
We treat the selected partition as fixed when computing pointwise
95\% confidence intervals.

The estimated effect ranges from 15.45 pp for participants aged 50--57
to 39.20 pp for those aged 18--26. All five pointwise confidence
intervals lie above zero (Table~\ref{emp:leaves}).

\begin{table}[htbp]
	\centering
	\renewcommand{\tablefont}{\normalsize}
	\setlength{\tabcolsep}{4pt}
	\tbl{Partner cooperation effects by age.}{%
		\begin{threeparttable}
			\begin{tabular*}{\linewidth}{@{\extracolsep{\fill}}lrrrr@{}}
				\toprule
				Age & $n$ & Defect / Coop. & Estimate & 95\% CI \\
				\midrule
				18--26 & 81 & 39 / 42 & 39.2008 & $[25.8404,52.5613]$ \\
				27--41 & 271 & 133 / 138 & 23.4694 & $[16.0767,30.8620]$ \\
				42--49 & 75 & 47 / 28 & 36.4268 & $[24.0761,48.7774]$ \\
				50--57 & 65 & 35 / 30 & 15.4530 & $[0.9505,29.9555]$ \\
				$\geq58$ or missing & 53 & 24 / 29 & 22.9974 & $[6.1991,39.7958]$ \\
				\bottomrule
			\end{tabular*}
			\begin{tablenotes}[flushleft]
				\small
				\raggedright
				\item[] \emph{Note.} Estimates and pointwise CIs are in pp.
			\end{tablenotes}
	\end{threeparttable}}
	\label{emp:leaves}
\end{table}

\begin{figure}[H]
	\centering
	\includegraphics[width=.87\linewidth]{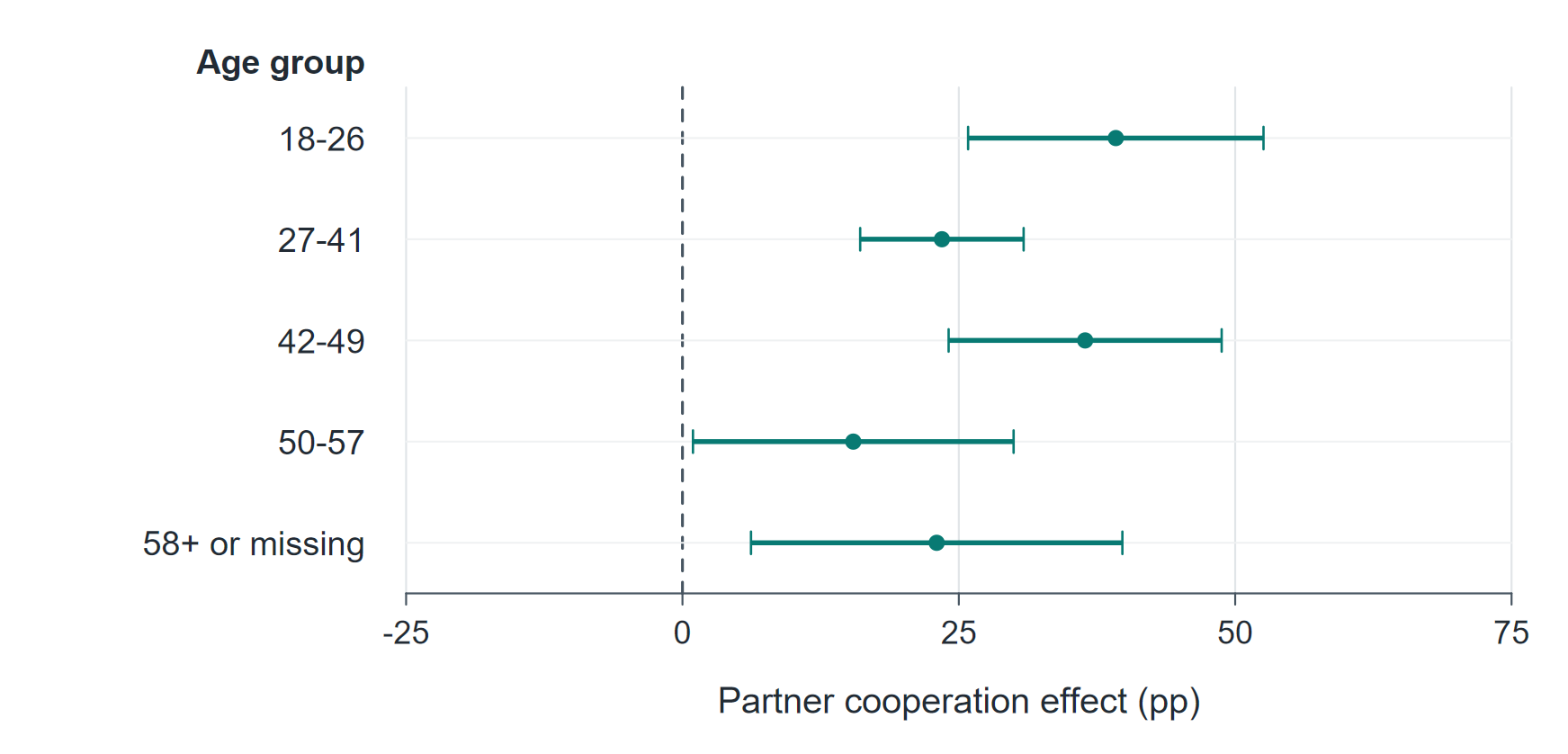}
	\figwidth=\linewidth
	\caption{Partner cooperation effects by age with pointwise 95\% CIs.}
	\label{fig:empirical_leaf_intervals}
\end{figure}

Figure~\ref{fig:empirical_leaf_intervals} shows the same estimates and
intervals. The largest leaf (ages 27--41, $n=271$) has the narrowest
interval, and the smallest leaf ($n=53$) has the widest.

To estimate the overall effect, we average the score contrasts across
all 545 participants (Table~\ref{emp:root}). The estimated effect is 26.59 pp
(95\% CI $[21.34,31.84]$, $p<0.001$). The confidence interval and test
use a Student $t$ approximation with 544 degrees of freedom.

\begin{table}[htbp]
	\centering
	\renewcommand{\tablefont}{\normalsize}
	\setlength{\tabcolsep}{4pt}
	\tbl{Partner cooperation effect under robot presentation.}{%
		\begin{threeparttable}
			\begin{tabular*}{\linewidth}{@{\extracolsep{\fill}}lrrrr@{}}
				\toprule
				Spec. & Estimate & SE & 95\% CI & $p$\\
				\midrule
				Age and sex & 26.5886 & 2.6714 & $[21.3411,31.8361]$ & $<0.001^{***}$\\
				\bottomrule
			\end{tabular*}
			\begin{tablenotes}[flushleft]
				\small
				\raggedright
				\item[] \emph{Note.} Estimates, SEs and CIs are in pp. $^{***}p<0.01$, $^{**}p<0.05$, $^{*}p<0.10$.
			\end{tablenotes}
	\end{threeparttable}}
	\label{emp:root}
\end{table}

\FloatBarrier
\subsubsection{Identity and partner strategy effects}
\label{sec:factorial_application}

In the joint analysis, we estimate overall effects for all 1,041
participants assigned to an always-cooperative or always-defecting
partner. The experiment used wording, names and images to present the
partner as a robot or a human. The numbers of participants in states
$(0,0,0)$, $(0,0,1)$, $(1,0,0)$ and $(1,0,1)$ were 240, 256, 278 and
267, respectively. Given $\calF_M$, we assume that joint
assignment in this retained sample is independent of the potential
outcomes, with $p_i(z,\boldsymbol g)=1/4$ for $z\in\{0,1\}$ and
$\boldsymbol g\in\{(0,0),(0,1)\}$.

We fit a separate fractional logistic regression with four state
intercepts, common slopes for age and sex, and the same ridge penalty.
We estimate the mean outcome under each state by averaging the AIPW
scores $\widehat\phi_{i,M}(z,\boldsymbol g)$ across all 1,041
participants. For each partner strategy, the identity contrast compares
robot presentation with human presentation. We also report the equally
weighted average of the two identity contrasts. Within each presentation
condition, the strategy contrast compares always-cooperative and
always-defecting partners. The identity and strategy contrasts correspond
to the direct and cross-cluster exposure contrasts, respectively, in
Section~\ref{sec:identification}.

We estimate the joint covariance of the five contrasts from the
combined AIPW and model-fitting contributions. Tests and 95\% confidence
intervals use a Student $t$ approximation with 1,040 degrees of freedom.

\begin{table}[htbp]
	\centering
	\renewcommand{\tablefont}{\normalsize}
	\setlength{\tabcolsep}{4pt}
	\tbl{Effects of partner presentation and strategy.}{%
		\begin{threeparttable}
			\begin{tabular*}{\linewidth}{@{\extracolsep{\fill}}lrrrr@{}}
				\toprule
				Contrast & Estimate & SE & 95\% CI & $p$\\
				\midrule
				Identity, defecting partner & $-1.5022$ & 1.2910 & $[-4.0354,1.0311]$ & $0.2449$\\
				Identity, cooperative partner & $-25.2382$ & 3.6845 & $[-32.4682,-18.0082]$ & $<0.001^{***}$\\
				Average identity effect & $-13.3702$ & 1.9520 & $[-17.2006,-9.5398]$ & $<0.001^{***}$\\
				Strategy, human presentation & $50.4077$ & 2.8275 & $[44.8594,55.9560]$ & $<0.001^{***}$\\
				Strategy, robot presentation & $26.6717$ & 2.6750 & $[21.4226,31.9207]$ & $<0.001^{***}$\\
				\bottomrule
			\end{tabular*}
			\begin{tablenotes}[flushleft]
				\small
				\raggedright
				\item[] \emph{Note.} Estimates, SEs and CIs are in pp. $^{***}p<0.01$, $^{**}p<0.05$, $^{*}p<0.10$.
			\end{tablenotes}
	\end{threeparttable}}
	\label{emp:factorial_results}
\end{table}

Table~\ref{emp:factorial_results} reports the five contrasts.
With a cooperative partner, the estimated effect of robot presentation
is $-25.24$ pp (95\% CI $[-32.47,-18.01]$). With a defecting partner,
it is $-1.50$ pp (95\% CI $[-4.04,1.03]$). The average identity effect
is $-13.37$ pp. The estimated effect of partner cooperation is 50.41 pp
under human presentation and 26.67 pp under robot presentation.

\section{Conclusion}
\label{sec:discussion}

We develop NCT-AIPW for observational networks with interference within
and across clusters. The method uses coarse exposures to identify
subgroups and refined exposures to estimate direct effects at fixed
network exposure and to compare conditional mean outcomes across internal
and external exposure states. A common partition allows these comparisons
to be made within the same subgroups. The estimator combines outcome
regression with joint exposure weighting.

The theoretical analysis establishes consistency and asymptotic
normality of NCT-AIPW under the stated conditions. Its variance
estimator accounts for dependence between connected clusters.
At $M=2400$ under correlated cluster errors, NCT-AIPW has the lowest
MSE and MAE among the four methods in all 12 comparisons reported in
Table~\ref{tab:sim_extension_errors_main}. When both working models are
correctly specified, NCT-AIPW's mean squared errors and mean interval
widths decrease across the network sizes studied, while empirical
coverage remains close to 95\%. In the empirical application, the selected tree identified five age-based leaves among participants told that their partner was a robot. The estimated effect of partner cooperation was positive in all five leaves, with an overall estimate of 26.59 percentage points. The application illustrates how NCT-AIPW can complement an overall spillover effect estimate with interpretable subgroup-specific estimates.

Future research could extend NCT-AIPW to more varied network structures
and exposure measures. Further empirical applications could examine
settings in which both internal and external exposures vary.

\section*{Acknowledgement}
This work was supported by the Liaoning Social Science Planning Fund
Program (Grant No.~L25ZD030).

\section*{Supplementary material}
The Supplementary Material shows how the leaf contrasts are identified,
derives the NCT-AIPW estimator, and gives proofs of the asymptotic results.

\clearpage
\setcounter{page}{1}
\markboth{}{NCT-AIPW supplementary material}
\renewcommand{\printhistory}{}
\newcommand*{\mainpaperref}[1]{\ref*{#1}}
\newcommand*{\mainpapereqref}[1]{\textup{(\mainpaperref{#1})}}
\makeatletter
\let\@title\paperTitle
\@suppmaketitle
\@afterheading
\makeatother
\thispagestyle{manuscriptfirst}

\appendix
	
	\section{Identification, estimation and asymptotic proofs}
	\label{app:main_proofs}
	\renewcommand{\theequation}{\arabic{equation}}
	\setcounter{equation}{9}

This supplement shows how the leaf contrasts in the main paper are
identified and how their estimators and the tree splitting criterion
are obtained. It then gives the local approximation results and the
proofs for consistency, asymptotic normality and inference.

	\subsection{Identification of leaf contrasts}

	For individual $i$ in cluster $c$, let $H_{ci}=(Z_{ci},G_{ci})$ be the
	refined joint state, where $G_{ci}$ gives the within-cluster and
	cross-cluster exposure counts. The conditioning information
	$\calF_M$ consists of the pretreatment information for the network.
	For a supported refined state $u=(z,\boldsymbol g)$, write
	$p_{ci}(u)=\Prob(H_{ci}=u\mid\calF_M)$ and
	$\mu_{ci}(u)=\E(Y_{ci}\mid H_{ci}=u,\calF_M)$. Fix a pair of states
	$u=(z,\boldsymbol g)$ and $v=(z',\boldsymbol g')$. The two states share
	the same pretreatment target population. Throughout this subsection,
	the sums over individuals run over that population. For a fixed
	nonempty leaf $\ell$, let $J_{ci\ell}$ indicate membership in both the
	leaf and the target population, and let
	$N_\ell=\sum_{c,i}J_{ci\ell}$. The leaf rule and the target population
	are determined by $\calF_M$.

	\begin{lemma}[Identification of conditional means and leaf contrasts]
		\label{lem:exposure_identification}
		Under Assumptions~\mainpaperref{ass:consistency}--\mainpaperref{ass:positivity},
		for each target individual and supported state $u=(z,\boldsymbol g)$,
		\begin{equation}
			\E\{Y_{ci}(z,\boldsymbol g)\mid G_{ci}=\boldsymbol g,\calF_M\}
			=\mu_{ci}(u).
			\label{eq:response}
		\end{equation}
		The identified mean for state $u$ in leaf $\ell$ is
		\begin{equation}
			\mu_\ell(u)=\frac{1}{N_\ell}\sum_{c,i}J_{ci\ell}\mu_{ci}(u).
			\label{eq:leaf_identification}
		\end{equation}
		Hence the leaf contrast in \mainpapereqref{eq:target} is
		$\tau_\ell(u,v)=\mu_\ell(u)-\mu_\ell(v)$.
	\end{lemma}

	\begin{proof}[of Lemma~\ref{lem:exposure_identification}]
		Exact exposure sufficiency allows the potential outcome to be
		indexed by own treatment and the two exposure coordinates. Joint
		overlap ensures that the event $\{Z_{ci}=z,G_{ci}=\boldsymbol g\}$
		has positive conditional probability. Conditional unconfoundedness
		and consistency then give
		\[
		\begin{aligned}
			&\E\{Y_{ci}(z,\boldsymbol g)\mid G_{ci}=\boldsymbol g,\calF_M\}\\
			&\quad=\E\{Y_{ci}(z,\boldsymbol g)
				\mid Z_{ci}=z,G_{ci}=\boldsymbol g,\calF_M\}\\
			&\quad=\E(Y_{ci}\mid Z_{ci}=z,G_{ci}=\boldsymbol g,\calF_M).
		\end{aligned}
		\]
		This proves \eqref{eq:response}. Apply it to both states in the
		individual contrast and average the resulting means over the same
		$N_\ell$ target members to obtain \eqref{eq:leaf_identification}
		and the stated contrast.
	\end{proof}

	For a direct effect, both state means condition on the same exposure
	event $G_{ci}=\boldsymbol g$. Their difference is the conditional mean
	of $Y_{ci}(1,\boldsymbol g)-Y_{ci}(0,\boldsymbol g)$, averaged over the
	leaf. A within-cluster or cross-cluster exposure contrast holds own
	treatment and the other exposure component fixed. Its two means
	condition on their respective exposure events.

	\subsection{Derivation of the AIPW estimator and the split gain}

	Let $I_{ci,u}=\ind\{H_{ci}=u\}$. Iterated expectation gives
	\[
		\E(I_{ci,u}\mid\calF_M)=p_{ci}(u),\qquad
		\E(I_{ci,u}Y_{ci}\mid\calF_M)=p_{ci}(u)\mu_{ci}(u).
	\]
	Dividing the second identity by $p_{ci}(u)$ shows that the
	inverse-probability-weighted outcome has conditional mean $\mu_{ci}(u)$.
	For any bounded prediction $m_{ci}(u)$ fixed given $\calF_M$,
	adding $\{1-I_{ci,u}/p_{ci}(u)\}m_{ci}(u)$ leaves this mean unchanged.
	This gives the augmented score
	\[
		m_{ci}(u)
		+\frac{I_{ci,u}}{p_{ci}(u)}\{Y_{ci}-m_{ci}(u)\}.
	\]
	With working functions $\widetilde p_{ci}(u)>0$ and
	$\widetilde\mu_{ci}(u)$, write the score as
	\[
		\phi_{ci,M}(u;\widetilde p,\widetilde\mu)
		=\widetilde\mu_{ci}(u)
		+\frac{I_{ci,u}}{\widetilde p_{ci}(u)}
		\{Y_{ci}-\widetilde\mu_{ci}(u)\}.
	\]
	The prediction contributes for every target individual. The
	inverse-weighted residual contributes when that individual's observed
	state is $u$.

	In the sample, use the fitted outcome mean and the fitted joint
	probability, or the known probability when it is available. The
	scores $\widehat\phi_{ci,M}(u)=\phi_{ci,M}(u;\widehat p,\widehat\mu)$
	use bounded outcome predictions and a probability floor as specified
	in the main paper. Applying the leaf average in
	\eqref{eq:leaf_identification} to these scores gives
	\[
	\begin{aligned}
		\widehat\mu_\ell(u)
		&=\frac{1}{N_\ell}\sum_{c,i}J_{ci\ell}\widehat\phi_{ci,M}(u),\\
		\widehat\tau_\ell(u,v)
		&=\frac{1}{N_\ell}\sum_{c,i}J_{ci\ell}
		\{\widehat\phi_{ci,M}(u)-\widehat\phi_{ci,M}(v)\}
		=\frac{\sum_c\widehat T_{c\ell}}{N_\ell}.
	\end{aligned}
	\]
	Here $\widehat T_{c\ell}$ is the sum of score differences for the
	leaf's target members in cluster $c$.

	To construct the tree, use the coarse state $W_{ci}=f(H_{ci})$.
	For a supported $w$, define
	$p^W_{ci}(w)=\Prob(W_{ci}=w\mid\calF_M)$ and
	$\mu^W_{ci}(w)=\E(Y_{ci}\mid W_{ci}=w,\calF_M)$.
	Partitioning $\{W_{ci}=w\}$ into the corresponding refined states gives
	\[
	\begin{aligned}
		p^W_{ci}(w)
		&=\sum_{u:f(u)=w}p_{ci}(u),\\
		\mu^W_{ci}(w)
		&=\sum_{u:f(u)=w,\,p_{ci}(u)>0}
		\frac{p_{ci}(u)}{p^W_{ci}(w)}\,\mu_{ci}(u).
	\end{aligned}
	\]
	This is the mixture identity used in the main paper. Form the coarse
	scores $\widehat\phi^W_{ci}(w)$ by using $W_{ci}$,
	$\widehat p^W_{ci}(w)$ and $\widehat\mu^W_{ci}(w)$ in the same AIPW
	formula. The difference
	$\widehat\Gamma^W_{ci}(w,w')=
	\widehat\phi^W_{ci}(w)-\widehat\phi^W_{ci}(w')$ supplies the score
	contrast for each candidate split. The refined scores above give the
	reported effects within the selected leaves.

	Fix a coarse comparison $(w,w')$ and a candidate split $s$. Let
	$P$, $L$ and $R$ be the sets of target members in the parent and its
	two children. For $t\in\{P,L,R\}$, write $n_t=|t|$ and
	$\overline\Gamma_t=n_t^{-1}\sum_{(c,i)\in t}\widehat\Gamma_{ci}$,
	where $\widehat\Gamma_{ci}=\widehat\Gamma^W_{ci}(w,w')$.
	Use the parent count as the denominator in both losses.
	\[
	\begin{aligned}
		\widehat L_P(w,w')
		&=\frac{1}{n_P}\sum_{(c,i)\in P}
		(\widehat\Gamma_{ci}-\overline\Gamma_P)^2,\\
		\widehat L_s(w,w')
		&=\frac{1}{n_P}\sum_{t\in\{L,R\}}\sum_{(c,i)\in t}
		(\widehat\Gamma_{ci}-\overline\Gamma_t)^2.
	\end{aligned}
	\]

\begin{lemma}[Splitting loss identity]
	\label{lem:split_loss}
	For a fixed comparison and positive child counts, the reduction in
	squared loss is
	\[
		\widehat L_P(w,w')-\widehat L_s(w,w')
		=\frac{n_Ln_R}{n_P^2}
		(\overline\Gamma_L-\overline\Gamma_R)^2.
	\]
\end{lemma}

\begin{proof}[of Lemma~\ref{lem:split_loss}]
	For each child $t\in\{L,R\}$, expand
	$\widehat\Gamma_{ci}-\overline\Gamma_P
	=(\widehat\Gamma_{ci}-\overline\Gamma_t)
	+(\overline\Gamma_t-\overline\Gamma_P)$.
	The cross term sums to zero because the deviations from the child
	mean sum to zero. Thus
	\[
		\widehat L_P(w,w')-\widehat L_s(w,w')
		=\frac{n_L}{n_P}(\overline\Gamma_L-\overline\Gamma_P)^2
		 +\frac{n_R}{n_P}(\overline\Gamma_R-\overline\Gamma_P)^2.
	\]
	The parent mean is
	$\overline\Gamma_P=(n_L\overline\Gamma_L+n_R\overline\Gamma_R)/n_P$,
	with $n_P=n_L+n_R$. Substituting this mean into the right-hand side
	gives the claimed identity. Weighting the reduction for each
	comparison by $\omega_{w,w'}$ and summing over $\mathcal C_B$ gives
	the split gain in \mainpapereqref{eq:tree}.
\end{proof}

\subsection{Local approximation and adjustment}

\begin{theorem}[Local approximation of outcomes and joint states]
	\label{prop:ani_approximation}
	Under Assumptions~\mainpaperref{ass:consistency},
	\mainpaperref{ass:local_exchangeability} and~\mainpaperref{ass:ani}, for every
	$t>0$ and $s\geq 1$, almost surely,
	\begin{align}
		\max_{c,i}\Prob\{ |Y_{ci}-Y_{ci}^{(s)}(\bm Z_{B_s(c)})|>t
		    \mid\calF_M\}&\leq\gamma_M(s)/t,\notag\\
		\max_{c,i}\Prob(Z_{ci}\ne Z_{ci}^{(s)}\mid\calF_M)&\leq\eta_M(s).
		\label{eq:ani_probability}
	\end{align}
	To form $H_{ci}^{(s)}$, use the original exposure mapping and replace
	each treatment choice $Z_{dj}$ in $B_1(c)$ by its local version
	$Z_{dj}^{(s)}$, computed in the ball centered at $d$. Keep the
	pretreatment inputs of the mapping fixed. Then, almost surely,
	\begin{align}
		\Prob(H_{ci}\ne H_{ci}^{(s)}\mid\calF_M)
		    &\leq\left(\sum_{d\in B_1(c)}n_d\right)\eta_M(s),\notag\\
		|p_{ci}(u)-\Prob(H_{ci}^{(s)}=u\mid\calF_M)|
		    &\leq\left(\sum_{d\in B_1(c)}n_d\right)\eta_M(s).
		\label{eq:exposure_ani}
	\end{align}
\end{theorem}

\begin{proof}[of Theorem~\ref{prop:ani_approximation}]
	By consistency, $Y_{ci}=Y_{ci}(Z_{ci},G_{ci})$. Taking the conditional
	expectation of the bound in \mainpapereqref{eq:mean_ani} given $\calF_M$
	gives
	\[
		\E\{|Y_{ci}-Y_{ci}^{(s)}(\bm Z_{B_s(c)})|
		    \mid\calF_M\}\leq\gamma_M(s).
	\]
	The first inequality of \eqref{eq:ani_probability} follows by Markov's
	inequality. For the second, binary treatment choices satisfy
	$|Z_{ci}-Z_{ci}^{(s)}|=\ind\{Z_{ci}\ne Z_{ci}^{(s)}\}$, so
	\mainpapereqref{eq:selection_ani} gives the desired bound.

	The two joint states can differ only if at least one of the
	treatment choices in $B_1(c)$ changes. Therefore,
	\[
		\Prob(H_{ci}\ne H_{ci}^{(s)}\mid\calF_M)
		\leq\sum_{d\in B_1(c)}\sum_{j=1}^{n_d}
		\Prob(Z_{dj}\ne Z_{dj}^{(s)}\mid\calF_M)
		\leq\left(\sum_{d\in B_1(c)}n_d\right)\eta_M(s).
	\]
	For each $u$, the absolute difference between the two state indicators
	is bounded by $\ind\{H_{ci}\ne H_{ci}^{(s)}\}$. Taking conditional
	expectations proves the probability bound in \eqref{eq:exposure_ani}.
	Bounded cluster sizes and degrees make the prefactor uniformly
	bounded, so the bounds vanish uniformly as $s$ grows.
\end{proof}

Let $L_{ci}=L_{ci}(\calF_M)$ be a reduced pretreatment record. For a
supported state $u$, define
$p^L_{ci}(u;L_{ci})=\Prob(H_{ci}=u\mid L_{ci})$ and
$\mu^L_{ci}(u;L_{ci})=\E(Y_{ci}\mid H_{ci}=u,L_{ci})$. The following
equalities are sufficient for exact adjustment on the target
populations for the specified comparisons.
\begin{equation}
	\begin{aligned}
		p_{ci}(u)&=p^{L}_{ci}(u;L_{ci}),\\
		\mu_{ci}(u)&=\mu^{L}_{ci}(u;L_{ci}),\\
		J_{ci\ell}&=J_{ci\ell}(L_{ci}).
	\end{aligned}
	\label{add:eq:balancing}
\end{equation}
When the record is the pretreatment information within a fixed-radius
neighborhood, the first two equalities give a case of
Assumption~\mainpaperref{ass:local_approximation} with zero approximation
error.

\begin{theorem}[Local adjustment for NCT-AIPW]
	\label{add:prop:balancing}
	Suppose the identification assumptions and \eqref{add:eq:balancing}
	hold. For a supported state $u$, let $\widetilde p^L_{ci}(u;L_{ci})>0$
	and $\widetilde\mu^L_{ci}(u;L_{ci})$ be working functions fixed given
	the pretreatment record, with the outcome prediction bounded. Write
	$\phi^L_{ci,M}(u)$ for the AIPW score evaluated at these functions.
	Then, suppressing the argument $(u;L_{ci})$ in the reduced functions,
	\[
		\E\{\phi^L_{ci,M}(u)\mid\calF_M\}-\mu_{ci}(u)
		=\left(1-\frac{p^L_{ci}}{\widetilde p^L_{ci}}\right)
		    (\widetilde\mu^L_{ci}-\mu^L_{ci}).
	\]
	If either reduced working function is correct throughout the target
	population, the score has conditional mean $\mu_{ci}(u)$, and
	averaging over the members of a fixed candidate leaf gives its
	identified conditional mean in state $u$.
\end{theorem}

\begin{proof}[of Theorem~\ref{add:prop:balancing}]
	Since the working functions are fixed given $\calF_M$, the conditional
	mean of the weighted residual in the score equals
	\[
		\frac{p_{ci}(u)}{\widetilde p^L_{ci}}
		\{\mu_{ci}(u)-\widetilde\mu^L_{ci}\}.
	\]
	Add $\widetilde\mu^L_{ci}$, subtract $\mu_{ci}(u)$ and apply
	\eqref{add:eq:balancing} to obtain the stated product. The product is
	zero when either working function is correct. The leaf weights are
	fixed given $\calF_M$, so averaging preserves the identity.
\end{proof}

If \eqref{add:eq:balancing} holds for all supported refined states
mapping to a supported coarse state $w$, the coarse probability and
mean in \mainpapereqref{eq:mixturefull} can also be calculated from the
reduced record. In particular,
\[
	\begin{aligned}
		p^{W,L}_{ci}(w;L_{ci})
		&=\sum_{u:f(u)=w}p^{L}_{ci}(u;L_{ci}),\\
		\mu^{W,L}_{ci}(w;L_{ci})
		&=\sum_{u:f(u)=w,\,p^{L}_{ci}(u;L_{ci})>0}
		\frac{p^{L}_{ci}(u;L_{ci})}{p^{W,L}_{ci}(w;L_{ci})}
		\mu^{L}_{ci}(u;L_{ci}),
	\end{aligned}
\]

\begin{theorem}[Fitting rates for NCT-AIPW]
	\label{add:prop:rates}
	Suppose joint-exposure overlap and \eqref{add:eq:balancing} hold,
	and correctly specified models $p^L(u,l;\lambda_0)$ and
	$\mu^L(u,l;\lambda_0)$ are fitted
	on all $M$ clusters, with a joint parameter $\lambda_0$ of fixed
	dimension. Assume an identified interior optimum and a consistent
	interior solution. Assume uniformly bounded and continuous prediction
	and criterion derivatives through order two, a uniformly nonsingular
	population Hessian, and conditional uniform laws of large numbers
	for the criterion and its derivatives. Assume that probability floors
	and prediction bounds are inactive near $\lambda_0$.

	Let $\psi_c(\lambda)$ denote the cluster fitting score. Suppose
	$\sum_c\E\{\psi_c(\lambda_0)\mid\calF_M\}=0$ and that the average
	of the centered fitting scores is $\Op(M^{-1/2})$. Suppose the
	centered averages of the first derivatives of the two linear
	empirical terms in \eqref{eq:full_score_decomposition} are also
	$\Op(M^{-1/2})$ at $\lambda_0$, uniformly over the fixed finite
	family. Then
	\[
		\widehat\lambda-\lambda_0=\Op(M^{-1/2}),\qquad
		\alpha_M+\beta_M=\Op(M^{-1/2}),\qquad
		\alpha_M\beta_M=\Op(M^{-1}),\qquad
		\mathfrak s_M=\Op(M^{-1}).
	\]
	The quantities $\alpha_M$ and $\beta_M$ are defined in
	\mainpapereqref{eq:prediction_errors}, and $\mathfrak s_M$ is defined
	in Section~\mainpaperref{sec:results}.
\end{theorem}

\begin{proof}[of Theorem~\ref{add:prop:rates}]
	Let $\overline\psi_M(\lambda)=M^{-1}\sum_c\psi_c(\lambda)$.
	The fitting equation and the integral form of Taylor's formula give
	\[
		0=\overline\psi_M(\lambda_0)+
		\left\{\int_0^1\partial_\lambda\overline\psi_M
		\bigl(\lambda_0+t(\widehat\lambda-\lambda_0)\bigr)\,dt\right\}
		(\widehat\lambda-\lambda_0).
	\]
	The matrix in braces has a bounded inverse with probability tending
	to one, by consistency, the uniform derivative law of large numbers,
	and uniform nonsingularity. The zero sum of the conditional means and
	the bound on the centered fitting scores give
	$\overline\psi_M(\lambda_0)=\Op(M^{-1/2})$. Thus
	$\widehat\lambda-\lambda_0=\Op(M^{-1/2})$. By the bounded prediction
	derivatives and bounded cluster sizes, the two norms of the prediction
	errors are bounded by a constant times $\|\widehat\lambda-\lambda_0\|$.
	Taking the maxima in \mainpapereqref{eq:prediction_errors} gives the
	claimed sum and product rates.

	For a fixed leaf and state, expand each linear empirical term in
	\eqref{eq:full_score_decomposition} about $\lambda_0$. Each term
	is zero at $\lambda_0$ and has the form
	\[
		\left\{\frac1M\sum_{c,i}J_{ci\ell} D_{ci,u}\right\}^{\!\top}
		(\widehat\lambda-\lambda_0)
		+\Op(\|\widehat\lambda-\lambda_0\|^2),
	\]
	where $D_{ci,u}$ is the corresponding individual derivative. The
	derivative of the outcome prediction is multiplied by
	$1-\ind\{H_{ci}=u\}/p_{ci}(u)$, and the derivative of the reciprocal
	probability is multiplied by
	$\ind\{H_{ci}=u\}\{Y_{ci}-\mu_{ci}(u)\}$. Both multipliers have
	conditional mean zero given $\calF_M$, and the prediction derivatives
	and leaf indicators are fixed given $\calF_M$. The assumed derivative
	bound makes the coefficient of $\widehat\lambda-\lambda_0$ of order
	$\Op(M^{-1/2})$. The quadratic term is $\Op(M^{-1})$ by bounded
	derivatives, bounded outcomes, and overlap. Taking the finite maximum
	gives $\mathfrak s_M=\Op(M^{-1})$.
\end{proof}

The following local assignment model satisfies the probability part of
\eqref{add:eq:balancing}. Let $R_H$ be the fixed radius of the exposure
mapping, with $R_H=1$ in the main paper. Given $\calF_M$, suppose cluster
treatment vectors are independent with masses
$k_{t_d,M}(\bm z_d;X_{B_{R_T}(d)},\mathcal A_{d,R_T})$. Here $R_T$ is a
fixed radius, $\mathcal A_{d,R_T}$ records the local network structure,
and the observed type $t_d$ indexes one of a bounded number of
assignment rules. Use the same rule for clusters of the same type
under a consistent ordering of their rooted neighborhoods. Treatment
choices within a cluster may be dependent.

Let $L_{ci}$ record the needed covariates, types and network structure
in $B_{R_H+R_T}(c)$, the focal individual's position, and the variables
that define the target population and candidate leaves. Then
\begin{equation}
	\begin{aligned}
		p^L_{ci}(u;L_{ci})
		=\sum_{\bm z_{B_{R_H}(c)}}
		&\ind\{H_{ci}(\bm z_{B_{R_H}(c)})=u\}\\
		&{}\times\prod_{d\in B_{R_H}(c)}
		k_{t_d,M}(\bm z_d;X_{B_{R_T}(d)},\mathcal A_{d,R_T}).
	\end{aligned}
	\label{add:eq:local_law}
\end{equation}
The product gives the probability of each local treatment vector,
and the sum ranges over vectors that produce state $u$. Because every
term is determined by $L_{ci}$, this calculation also gives $p_{ci}(u)$.
If each required state can be produced by a local treatment vector
whose component cluster masses are bounded below, bounded neighborhood
size gives a uniform lower bound on $p_{ci}(u)$. Under the polynomial
neighborhood growth bound, the record contains at most
$K_L=\lceil C_0(1+R_H+R_T)^D\rceil$ clusters. With $d_X$ individual
covariates and $d_C$ cluster covariates, it has at most
$K_L(\bar n d_X+d_C)$ continuous coordinates and bounded-size structural
information. The outcome part of \eqref{add:eq:balancing} also holds if
the conditional mean depends on the pretreatment information through
this record, enlarged to a larger fixed radius when needed.

\begin{theorem}[Compatibility of exposure sufficiency, ANI and local adjustment]
	\label{prop:geometric_model}
	Consider a ring with the local assignment law
	\eqref{add:eq:local_law}, with $R_H=1$ and independent cluster
	selection factors. Let $\xi_d$ be uniformly bounded, independent
	mean-zero cluster innovations, independent of the pretreatment
	information and selection factors. Denote their average over clusters
	at distance $r$ from cluster $c$ by $\overline\xi_{c,r}$, with value
	zero when the shell is empty. Suppose that
	\[
		\begin{aligned}
			Y_{ci}(z,\boldsymbol g)
			    &=f_{ci}(z,\boldsymbol g,X_{B_R(c)})+U_{ci},\\
			U_{ci}&=\sum_{r=0}^{D_M}b_r\overline\xi_{c,r},\qquad
			    |b_r|\leq C\rho^r,\quad 0<\rho<1,
		\end{aligned}
	\]
	where $D_M$ is the graph diameter and $f_{ci}$ is uniformly bounded.
	The innovations are held fixed under treatment interventions.
	Use a reduced record that includes the required information within
	$B_{\max\{R,1+R_T\}}(c)$ and the target and leaf variables. Then
	the model satisfies exact exposure sufficiency, conditional
	unconfoundedness and \eqref{add:eq:balancing}. For
	$s\geq\max\{1,R,R_T\}$ it satisfies ANI with
	$\gamma_M(s)=C'\rho^{s+1}/(1-\rho)$ and $\eta_M(s)=0$, for a
	constant $C'$ independent of $M$ and $s$. Bounded local rules
	give uniform finite bounds for smaller radii.
\end{theorem}

\begin{proof}[of Theorem~\ref{prop:geometric_model}]
	Assignment affects the outcome only through $H_{ci}$, so complete
	assignments with the same state yield the same potential outcome.
	The innovations are independent of assignment conditional on $\calF_M$.
	Since the exposure is a function of the assignment given $\calF_M$,
	this independence gives the required unconfoundedness conditional on
	$G_{ci}$ and $\calF_M$. The innovations also have conditional mean zero,
	which gives
	$\mu_{ci}(z,\boldsymbol g)=f_{ci}(z,\boldsymbol g,X_{B_R(c)})$.
	This mean and the probability in \eqref{add:eq:local_law} both
	depend on the pretreatment information through the declared record.
	The overlap claim for feasible states follows when the stated lower
	bounds on the assignment masses hold.

	For $s\geq\max\{1,R,R_T\}$, the local outcome retains
	$f_{ci}\{H_{ci}(\bm z),X_{B_R(c)}\}$ and the innovation terms at
	distances at most $s$. The induced neighborhood preserves distances
	from $c$ to its members, since a shortest path to each member stays
	within the neighborhood. The full outcome and the local outcome
	therefore differ by the sum over distances $r>s$. If
	$\sup_d|\xi_d|\leq K$, this difference has absolute value bounded by
	\[
		K\sum_{r>s}|b_r|\leq \frac{KC\rho^{s+1}}{1-\rho}.
	\]
	The deterministic bound holds after conditioning on the assignment
	and $\calF_M$. The local selection mechanism uses the same selection
	factor and all of the inputs required by the radius-$R_T$ rule.
	It therefore reproduces $Z_{ci}$ at these radii, yielding
	$\eta_M(s)=0$. The geometric bound tends to zero uniformly in $M$.
\end{proof}

In this example, variation of $f_{ci}$ with $g^{\rm ext}$ gives
cross-cluster treatment interference. The innovation sums can also
induce outcome dependence across clusters when they share innovations.

\subsection{Double robustness and consistency}

	\begin{proof}[of Theorem~\mainpaperref{thm:consistency}]
		Fix a supported refined state $u$ and put
		$I_{ci,u}=\ind\{H_{ci}=u\}$. Let $\widetilde p_{ci}(u)$ and
		$\widetilde\mu_{ci}(u)$ be working functions that are fixed given
		$\calF_M$, with $\widetilde p_{ci}(u)\geq\varepsilon$. Since
		$\mu_{ci}(u)=\E(Y_{ci}\mid H_{ci}=u,\calF_M)$,
		\[
		\begin{aligned}
			\E(I_{ci,u}\mid\calF_M)&=p_{ci}(u),\\
			\E(I_{ci,u}Y_{ci}\mid\calF_M)&=p_{ci}(u)\mu_{ci}(u).
		\end{aligned}
		\]
		Substituting these expectations into the AIPW score gives
		\[
		\E\{\phi_{ci,M}(u;\widetilde p,\widetilde\mu)\mid\calF_M\}
		=\widetilde\mu_{ci}(u)
		+\frac{p_{ci}(u)}{\widetilde p_{ci}(u)}
		  \{\mu_{ci}(u)-\widetilde\mu_{ci}(u)\}.
		\]
		Thus the conditional bias factors as
		\begin{equation}
			\begin{aligned}
			&\E\{\phi_{ci,M}(u;\widetilde p,\widetilde\mu)\mid\calF_M\}
			-\mu_{ci}(u)\\
			&\qquad=
			\frac{\widetilde p_{ci}(u)-p_{ci}(u)}{\widetilde p_{ci}(u)}
			\{\widetilde\mu_{ci}(u)-\mu_{ci}(u)\}.
			\end{aligned}
			\label{eq:dridentity}
		\end{equation}
		The bias is zero if either working function equals the corresponding
		true function. For a fitted score, we control the error through the
		following sample decomposition.

		Write $\delta p_{ci}(u)=\widehat p_{ci}(u)-p_{ci}(u)$ and
		$\delta\mu_{ci}(u)=\widehat\mu_{ci}(u)-\mu_{ci}(u)$. Subtract the
		score at the true functions from the fitted score and use
		\[
		1-\frac{I_{ci,u}}{\widehat p_{ci}(u)}
		=1-\frac{I_{ci,u}}{p_{ci}(u)}
		 +\frac{I_{ci,u}\delta p_{ci}(u)}
		        {p_{ci}(u)\widehat p_{ci}(u)}.
		\]
		This gives the exact identity
		\begin{equation}
			\begin{aligned}
			\widehat\phi_{ci,M}(u)-\phi^0_{ci,M}(u)
			={}&\delta\mu_{ci}(u)
			\left\{1-\frac{I_{ci,u}}{p_{ci}(u)}\right\}\\
			&+I_{ci,u}\{Y_{ci}-\mu_{ci}(u)\}
			\left\{\frac1{\widehat p_{ci}(u)}-\frac1{p_{ci}(u)}\right\}\\
			&+\frac{I_{ci,u}\delta p_{ci}(u)\delta\mu_{ci}(u)}
			           {p_{ci}(u)\widehat p_{ci}(u)}.
			\end{aligned}
			\label{eq:full_score_decomposition}
		\end{equation}
		For each of the first two terms, form the sum over individuals with
		weights $J_{ci\ell}$ and divide by $M$. The largest absolute value
		of these sums over both terms, candidate leaves, comparisons and their
		required states is $\mathfrak s_M$.

		Assumption~\mainpaperref{ass:positivity} gives $p_{ci}(u)\geq\eta$ on
		the comparison's target population. By construction,
		$\widehat p_{ci}(u)\geq\varepsilon$. Since $J_{ci\ell}$ is zero outside
		this population and both $J_{ci\ell}$ and $I_{ci,u}$ are indicators,
		the Cauchy--Schwarz inequality bounds the last sum by
		\[
		\begin{aligned}
		&\left|\frac1M\sum_{c,i}J_{ci\ell}
		   \frac{I_{ci,u}\delta p_{ci}(u)\delta\mu_{ci}(u)}
		        {p_{ci}(u)\widehat p_{ci}(u)}\right|\\
		&\qquad\leq
		\frac{\|\delta p(u)\|_M\|\delta\mu(u)\|_M}{\eta\varepsilon}
		\leq \frac{\alpha_M\beta_M}{\eta\varepsilon}.
		\end{aligned}
		\]
		The norms are taken over the common target population as in
		\mainpapereqref{eq:prediction_errors}. Taking the difference of the
		two state scores therefore yields
		\begin{equation}
			\max_{\ell,\,\text{comparisons}}
			\left|M^{-1}\sum_c(\widehat T_{c\ell}-T^0_{c\ell})\right|
			\leq 4\mathfrak s_M+\frac{2\alpha_M\beta_M}{\eta\varepsilon}.
			\label{eq:full_remainder_bound}
		\end{equation}
		If one prediction error is $\op(1)$ and the other is $\Op(1)$,
		their product is $\op(1)$. With $\mathfrak s_M=\op(1)$, the bound
		is $\op(1)$ uniformly over the candidate family.

		For a fixed candidate leaf and comparison $(u,v)$, the
		$J_{ci\ell}$ are measurable with respect to $\calF_M$. The conditional
		score identity and Lemma~\ref{lem:exposure_identification} give
		\[
		\begin{aligned}
			\E(T^0_{c\ell}\mid\calF_M)
			&=\sum_i J_{ci\ell}\{\mu_{ci}(u)-\mu_{ci}(v)\},\\
			\sum_c\E(T^0_{c\ell}\mid\calF_M)
			&=\tau_\ell\sum_{c,i} J_{ci\ell}.
		\end{aligned}
		\]
		Both states are averaged over the same leaf members, so
		$\widehat\tau_\ell=\sum_c\widehat T_{c\ell}/\sum_{c,i}J_{ci\ell}$.
		Subtracting the identified contrast gives
		\begin{equation}
			\begin{aligned}
			\widehat\tau_\ell-\tau_\ell
			={}&
			\frac{M^{-1}\sum_c\{T^0_{c\ell}-\E(T^0_{c\ell}\mid\calF_M)\}}
			     {M^{-1}\sum_{c,i}J_{ci\ell}}\\
			&+\frac{M^{-1}\sum_c(\widehat T_{c\ell}-T^0_{c\ell})}
			           {M^{-1}\sum_{c,i}J_{ci\ell}}.
			\end{aligned}
			\label{eq:leaf_error_decomposition}
		\end{equation}
		By the assumed law of large numbers for the scores at the true
		functions, the first numerator is uniformly $\op(1)$.
		Equation~\eqref{eq:full_remainder_bound} gives the same bound for the
		second numerator. Assumption~\mainpaperref{ass:means} bounds the
		normalized leaf count below by $a>0$ on an event with probability
		tending to one. The maximum absolute estimation error over the fixed
		finite candidate family is therefore $\op(1)$.
		Every leaf selected by the tree belongs to that family, so the same
		bound applies to the selected leaves.
	\end{proof}

	\subsection{Asymptotic normality and variance estimation}

	\begin{proof}[of Theorem~\mainpaperref{thm:clt}]
		Fix a candidate leaf $\ell$ and a comparison of refined states $u$ and
		$v$. Let $a_{\ell,M}=M^{-1}\sum_{c,i}J_{ci\ell}$ be the leaf count
		divided by $M$, with the count taken over the comparison's common
		target population. The consistency proof gives the exact identity
		\[
		\widehat\tau_\ell-\tau_\ell
		=\frac{1}{M}\sum_{c=1}^M U_{c\ell,M}
		+\frac{M^{-1}\sum_{c=1}^M(\widehat T_{c\ell}-T^0_{c\ell})}
		{a_{\ell,M}}.
		\]
		The bound in \eqref{eq:full_remainder_bound} and the conditions
		$\mathfrak s_M=\op(M^{-1/2})$ and
		$\alpha_M\beta_M=\op(M^{-1/2})$ make the second numerator
		$\op(M^{-1/2})$ uniformly over the candidate family.
		Assumption~\mainpaperref{ass:means} bounds $a_{\ell,M}$ away
		from zero with probability tending to one. This proves
		\mainpapereqref{eq:linear}.

		For a prespecified leaf and comparison, the assumed conditional
		central limit approximation gives
		\[
		\frac{M^{-1/2}\sum_{c=1}^M U_{c\ell,M}}
		{\sqrt{\Omega_{\ell,M}(\calF_M)}}
		\xrightarrow{d} N(0,1)
		\]
		conditionally in probability. Because $\Omega_{\ell,M}(\calF_M)$
		is bounded away from zero with probability tending to one, the
		remainder in \mainpapereqref{eq:linear} is negligible after scaling
		by $\sqrt M/\sqrt{\Omega_{\ell,M}(\calF_M)}$. Also,
		$\widehat\Omega_{\ell,M}-\Omega_{\ell,M}(\calF_M)=\op(1)$ implies
		$\widehat\Omega_{\ell,M}/\Omega_{\ell,M}(\calF_M)=1+\op(1)$.
		Slutsky's theorem gives the stated limit with the estimated variance.
	\end{proof}

	The variance in the preceding proof is the conditional variance of
	$M^{-1/2}\sum_c U_{c\ell,M}$. It includes covariances between clusters.
	The center of $T^0_{c\ell}$ is
	$\sum_i J_{ci\ell}\{\mu_{ci}(u)-\mu_{ci}(v)\}$.
	When both auxiliary functions are consistently estimated, its fitted
	counterpart is obtained by substituting $\widehat\mu$ for $\mu$. Thus
	\[
	\widehat U_{c\ell,M}
	=
	\frac{\widehat T_{c\ell}
	-\sum_i J_{ci\ell}\{\widehat\mu_{ci}(u)-\widehat\mu_{ci}(v)\}}
	{a_{\ell,M}}.
	\]
	For the symmetric kernel in the main paper, define
	\[
	Q_{\ell,M}(V)=\frac{1}{M}\sum_{c,c'}k_{cc',M}V_{c\ell,M}V_{c'\ell,M}.
	\]
	The kernel conditions give
	$Q_{\ell,M}(U)-\Omega_{\ell,M}(\calF_M)=\op(1)$ and
	$Q_{\ell,M}(\widehat U)-Q_{\ell,M}(U)=\op(1)$ uniformly over the
	candidate family. Adding these two differences gives consistency
	before imposing the lower bound. Taking
	$\widehat\Omega_{\ell,M}=\max\{Q_{\ell,M}(\widehat U),M^{-1}\}$
	preserves consistency because the target variance is bounded away
	from zero with probability tending to one. The resulting pointwise
	95\% confidence interval for a prespecified leaf and comparison is
	\[
	\widehat\tau_\ell\ \pm\
	1.96\sqrt{\widehat\Omega_{\ell,M}/M}.
	\]

	\subsection{Joint expansion with fitted working models}

	\begin{proof}[of Theorem~\mainpaperref{prop:joint_expansion}]
		Fix a candidate leaf $\ell$ and a comparison of refined states
		$u$ and $v$. Write $T_{c\ell}(\lambda)$ for the cluster score
		total at the working parameter $\lambda$. Use the normalized count
		$a_{\ell,M}=M^{-1}\sum_{c,i}J_{ci\ell}$ and define
		\[
		\begin{aligned}
			H_M
			&=-\frac{1}{M}\sum_{c=1}^M
			\E\{\partial_\lambda\psi_c(\lambda_M^*)\mid\calF_M\},\\
			\tau_\ell^*
			&=\frac{1}{M a_{\ell,M}}\sum_{c=1}^M
			\E\{T_{c\ell}(\lambda_M^*)\mid\calF_M\},\\
			d_{\ell,M}
			&=\frac{1}{M a_{\ell,M}}\sum_{c=1}^M
			\E\{\nabla_\lambda T_{c\ell}(\lambda_M^*)\mid\calF_M\}.
		\end{aligned}
		\]
		Here $d_{\ell,M}$ is a column vector. The uniform bound on the
		individual score derivatives also bounds $d_{\ell,M}$, since it
		averages the derivatives over leaf members.

		Let $\widehat H_M=-M^{-1}\sum_c
		\partial_\lambda\psi_c(\lambda_M^*)$. Expanding the fitting
		equations and applying the assumed Taylor remainder bound gives
		\[
		0=\frac{1}{M}\sum_{c=1}^M\psi_c(\lambda_M^*)
		-\widehat H_M(\widehat\lambda-\lambda_M^*)+\op(M^{-1/2}).
		\]
		The derivative law of large numbers gives
		$\widehat H_M-H_M=\op(1)$. Uniform nonsingularity of $H_M$ then
		implies that $\widehat H_M$ is invertible with probability tending
		to one and $\widehat H_M^{-1}-H_M^{-1}=\op(1)$. The fitting-score
		bound gives $\widehat\lambda-\lambda_M^*=\Op(M^{-1/2})$. Since the
		conditional means of the fitting scores sum to zero at
		$\lambda_M^*$, the expansion becomes
		\[
		\widehat\lambda-\lambda_M^*
		=H_M^{-1}\frac{1}{M}\sum_{c=1}^M
		\bigl[\psi_c(\lambda_M^*)-\E\{\psi_c(\lambda_M^*)\mid\calF_M\}\bigr]
		+\op(M^{-1/2}).
		\]

		The leaf count is $\calF_M$-measurable and $a_{\ell,M}$ is bounded
		away from zero with probability tending to one. In the Taylor
		expansion of the leaf estimator, the derivative law of large
		numbers and the fitting rate allow its sample derivative to be
		replaced by $d_{\ell,M}$ at a cost of $\op(M^{-1/2})$.
		Subtracting $\tau_\ell^*$ gives
		\[
		\begin{aligned}
			\widehat\tau_\ell-\tau_\ell^*
			={}&\frac{1}{M a_{\ell,M}}\sum_{c=1}^M
			\bigl[T_{c\ell}(\lambda_M^*)
			-\E\{T_{c\ell}(\lambda_M^*)\mid\calF_M\}\bigr]\\
			&+d_{\ell,M}^{\top}(\widehat\lambda-\lambda_M^*)
			+\op(M^{-1/2}).
		\end{aligned}
		\]
		Substituting the fitting expansion proves
		\mainpapereqref{eq:full_joint_expansion} with
		\[
		\begin{aligned}
			W_{c\ell,M}
			={}&\frac{T_{c\ell}(\lambda_M^*)
			-\E\{T_{c\ell}(\lambda_M^*)\mid\calF_M\}}
			{a_{\ell,M}}\\
			&+d_{\ell,M}^{\top}H_M^{-1}
			\bigl[\psi_c(\lambda_M^*)-\E\{\psi_c(\lambda_M^*)\mid\calF_M\}\bigr].
		\end{aligned}
		\]
		Both parts of $W_{c\ell,M}$ have conditional mean zero. The first
		captures variation in the evaluation scores and the second
		captures variation from fitting the working models.

		If either working function equals its true counterpart for each
		required state and target individual, \eqref{eq:dridentity} gives
		$\E\{T_{c\ell}(\lambda_M^*)\mid\calF_M\}
		=\sum_i J_{ci\ell}\{\mu_{ci}(u)-\mu_{ci}(v)\}$.
		Summing over clusters gives $\tau_\ell^*=\tau_\ell$.

		To check when fitting contributes at first order, write
		$p_{ci,\lambda}(u)$ and $\mu_{ci,\lambda}(u)$ for the working
		functions. At $\lambda=\lambda_M^*$, the conditional mean of the
		individual score gradient is
		\[
		\begin{aligned}
			&\E\{\nabla_\lambda\phi_{ci,M}(u;\lambda)\mid\calF_M\}\\
			&\quad=
			\left\{1-\frac{p_{ci}(u)}{p_{ci,\lambda}(u)}\right\}
			\nabla_\lambda\mu_{ci,\lambda}(u)\\
			&\qquad-
			\frac{p_{ci}(u)\{\mu_{ci}(u)-\mu_{ci,\lambda}(u)\}}
			{p_{ci,\lambda}(u)^2}\nabla_\lambda p_{ci,\lambda}(u).
		\end{aligned}
		\]
		This follows by differentiating the individual AIPW score and taking
		conditional expectations. When both working functions are correct,
		both terms vanish. When the joint probabilities are known, the
		first factor is zero and the probability gradient is zero for the
		remaining outcome parameters. In either case, averaging the
		gradient contrast over the leaf gives $d_{\ell,M}=0$.
	\end{proof}

	For inference with fitted working models, estimate both parts of
	$W_{c\ell,M}$, including their conditional centers, and insert the
	combined contributions into the kernel variance formula. This
	incorporates the covariance between the evaluation and fitting terms.
	Under the joint limit and kernel covariance conditions for this array,
	the same standardization argument applies to
	\mainpapereqref{eq:full_joint_expansion} for a prespecified leaf and
	comparison. The interval targets $\tau_\ell^*$, which equals $\tau_\ell$
	when either working function is correct on the required states and
	target population.

\end{document}